\pdfoutput=1
\documentclass[11pt,a4paper]{article}
\usepackage[T1]{fontenc}
\usepackage[utf8]{inputenc}
\usepackage{lmodern}
\usepackage{textcomp}
\usepackage[british]{babel}
\usepackage[margin=25mm]{geometry}
\usepackage{amsmath,amssymb}
\usepackage{graphicx}
\usepackage{longtable,booktabs,array,calc}
\usepackage{etoolbox}
\usepackage[authoryear,round]{natbib}
\usepackage{xcolor}
\usepackage[colorlinks=true,linkcolor=blue!50!black,citecolor=blue!50!black,urlcolor=blue!50!black]{hyperref}
\providecommand{\tightlist}{\setlength{\itemsep}{0pt}\setlength{\parskip}{0pt}}
\AtBeginEnvironment{longtable}{\small}
\title{\scshape Regularising Coulomb Friction in the Discrete Element Method: A Constitutive Synthesis of Tangential Compliance, Viscous Damping and Stored-Energy Admissibility}
\author{Y.~T.~Feng\thanks{E-mail: y.feng@swansea.ac.uk} \\
	\normalsize Zienkiewicz Institute for Modelling, Data and AI,\\
	\normalsize Faculty of Science and Engineering,
	Swansea University, Swansea SA1 8EN, UK\\[4pt]
	Tingting Zhao\thanks{E-mail: zhaotingting@tyut.edu.cn}\\
	\normalsize College of Aeronautics and Astronautics\\
	\normalsize Taiyuan University of Technology, Shanxi 030024, China
}
\date{}

\begin{document}
\maketitle

\begin{abstract}
In explicit discrete element modelling, Coulomb friction is regularised by tangential compliance and viscous damping. Coulomb's law, however, bounds only the resultant tangential force, leaving unspecified which velocity drives the dashpot, which component forces are bounded and how stored elastic energy evolves under decreasing normal load. To understand its constitutive behaviour, each damped model is interpreted at a single contact through a rheological network and examined against two tiers of criteria: resultant admissibility with passivity, and a postulated bound on stored elastic energy. Algebraic rules driven by the total relative velocity impose the bounds by projection, whereas the continuous spring-dashpot-slider (C-SDS) law of F\"uhrer et al.~(2024) is passive with a network-derived dashpot velocity, yet can retain a spring force above a falling friction limit. None of the laws considered combines a network-derived dashpot velocity with a bound on the spring force, and a new double-slider law is proposed to do so without an additional parameter. With positive damping, its backward-Euler update coincides with the C-SDS law exactly when the spring force returned by that law stays within the friction limit, which holds from admissible initial states for any non-decreasing friction limit, including direction changes in an isotropic tangent plane. Prescribed loading paths show that identical transmitted forces can conceal different stored energies, observable on reloading or arrest. The three-dimensional update reduces to one monotone scalar equation, and the interpretation extends to independent scalar Type C rolling resistance.

\end{abstract}

\section{Introduction}\label{sec:intro}

As one of the most important contact laws in the discrete element method (DEM)~\citep{cundall1979}, Coulomb friction not only acts as a major energy dissipation mechanism but also governs whether contacts stick or slide and, to a certain extent, how particle assemblies transmit shear. In its ideal form, represented by a Coulomb slider, the magnitude of the friction force during sliding equals the product of the friction coefficient and the normal force, whereas at zero sliding velocity (sticking) any resistance within this limit is admissible. This multivalued sticking condition can cause numerical difficulties within an explicit DEM framework, because the friction law alone does not determine the resistance required to maintain sticking.

A common approach to regularising this multivalued sticking condition is to introduce a tangential spring of finite stiffness. The spring can be interpreted as the compliance of real contacting bodies before gross sliding \citep{mindlin1949}, which, unlike the irreversible micro-slip of Mindlin-Deresiewicz partial slip \citep{mindlin1953}, is fully recoverable.

However, the spring of this compliant tangential contact model stores elastic energy, which, together with particle inertia, gives rise to an oscillatory sticking mode. Moreover, the stored elastic energy can persist after sliding is established, because the spring remains mobilised at the friction limit while further displacement is accommodated by sliding. To suppress this undesirable behaviour, tangential viscous damping (a dashpot) is introduced as a secondary regularisation, resulting in the conventional damped elasto-plastic Coulomb friction models, referred to here as spring-dashpot-slider (SDS) models~\citep{tsuji1992,direnzo2004,kruggel2008,luding2008,thornton2013}. However, a dashpot dissipates energy only while the deformation driving it continues to evolve, so its position relative to the spring and slider determines when stored elastic energy is dissipated, when it persists and how it is released.

Once spring, dashpot and Coulomb slider are combined, however, Coulomb's law alone no longer specifies a unique model. Although it bounds the resultant tangential force, it does not determine which component forces should be limited, which velocity should drive the viscous damping, how an excess trial force should be redistributed between the elastic history and the viscous force, or what should happen to the stored elastic energy when the applied normal load decreases or the contact separates.

Over the last several decades, a wide variety of SDS friction models have been proposed, each of which answers these questions, explicitly or implicitly. Some variants represent additional physics, such as load-dependent contact stiffness, partial slip or adhesion, whereas many others are different regularisations of the same underlying law and differ only in their update rules. Only the latter are considered here. The problem is that different answers may produce different friction laws, even from the same stiffness, damping and friction coefficients.

Recently, by distinguishing the rate of tangential spring deformation from the relative surface velocity during sliding, \citet*{fuhrer2024} proposed a continuous spring-dashpot-slider (C-SDS) law, which satisfies the Coulomb bound and has a consistent energy balance. Yet as the normal load falls, an opposing viscous force can keep the resultant tangential force within the current friction limit while the spring (elastic) force lies outside it.

The energetic consequences of unloading are well established when the stiffness varies \citep{elata1996,agnolin2007}. For a fixed stiffness, a fall in the maximum friction force alone can leave the spring carrying more force than the contact can transmit. In the purely elastic contact problem, local Coulomb friction bounds the transmitted tangential force by the current friction limit at every instant, including under decreasing normal load \citep{mindlin1953}.
Motivated by this reference problem and by the loss of load-bearing area during unloading, we investigate a postulate that bounds the recoverable (spring) force of the lumped viscoelastic element by the current friction limit. Identifying the transmitted force with the force of a lumped spring is, however, an additional modelling assumption, and its appropriateness for a given material is a separate physical question.

The aim of this work is to provide a physical interpretation of such doubly regularised friction models from a constitutive point of view. Each model is represented as a rheological network, which identifies the state variable that stores the friction history, the velocity across the dashpot and the forces that are bounded, and is examined against two tiers of criteria: a bound on the resultant tangential force with energetic passivity, and the postulated bound on the recoverable force.
Classifying a selected set of core friction laws by the origin of the dashpot velocity and by the criteria they satisfy reveals that none of them combines two properties: a dashpot velocity determined by the kinematics of the network and a bound on the recoverable elastic force.

To fill this gap, a new double-slider law is proposed. An inner slider is placed in series with the spring and the dashpot spans both, the same topology as the extended Kelvin-Voigt element used by \citet{yang2025} for the continuum stress in loose sand, while the outer Coulomb slider of the C-SDS law is retained. Both sliders share the same evolving friction limit. The inner slider limits the spring force and the outer slider limits the resultant tangential force, so outer slip bypasses the dashpot whereas inner slip contributes to its velocity.

For the backward-Euler updates, a necessary and sufficient condition for inner slip is established, which determines when the double-slider law responds identically to the C-SDS law. Three prescribed loading paths are also examined to show how identical transmitted forces can conceal different stored elastic energies. The difference is not merely formal: in an undamped linear normal impact with typical parameters (equal tangential and normal stiffnesses, nominal damping ratio 0.3), a C-SDS spring sliding throughout the contact can retain about one fifth of the elastic energy of a spring fully mobilised at the peak friction limit at separation, whereas the double-slider law retains none.

Extending the scalar construction to a three-dimensional contact introduces issues absent from reversal along a fixed axis: the loading direction can rotate within the tangent plane, the stored elastic deformation must be transported between tangent planes without altering its energy \citep{kuhn2020}, and the two sliders can activate simultaneously in different directions. Using established return-mapping and incremental-minimisation techniques (\citealp{simo1998}; \citealp{ortiz1999}; cf.~\citealp{castro2023}), the scalar double-slider law is extended to three dimensions, in which the isotropic update requires iteration only when both sliders slip and then reduces to a single monotone scalar equation. The division of slip between the two sliders selected by the dashpot as its viscosity vanishes is also derived. Furthermore, the double-slider construction and its interpretation are transferred to independent scalar Type C rolling resistance \citep{iwashita1998,ai2011,wensrich2012}, yielding a double-slider rolling resistance model with analogous properties.

The analysis is, however, confined to a single contact under prescribed tangential motion and normal load, with constant stiffness and damping coefficients. This level is chosen deliberately. As the question addressed is constitutive, prescribing the tangential kinematics and the friction limit independently removes the feedback from particle inertia that would otherwise obscure differences between the laws. The response of particle assemblies, including the stability of the coupled explicit integration, is outside the scope of the present work and is examined in the companion study by \citet{fengliang2027}. Coupled force-moment yield surfaces and twisting resistance are also not considered. No claim of assembly-level superiority is made: as the C-SDS and double-slider laws coincide whenever the returned spring force remains admissible, differences in assembly response can arise only from contacts that unload in this way.

The remainder of the paper is organised as follows. Section~\ref{sec:criteria} sets out the two tiers of criteria, Section~\ref{sec:existing} interprets and classifies the selected core friction laws and Section~\ref{sec:m4} formulates the proposed double-slider law. Three discriminating loading paths, namely complete unloading (P1), partial unloading and reloading (P2) and rapid reversal followed by arrest (P3), are examined in Section~\ref{sec:paths}. The extensions to three dimensions and to rolling resistance are presented in Sections~\ref{sec:3d} and~\ref{sec:rolling}, followed by a discussion of experimental identifiability and of the limits of the constitutive interpretation in Section~\ref{sec:discussion} and the conclusions in Section~\ref{sec:conclusions}. Discrete return algorithms, finite-step predictions, supplementary derivations and a summary of the double-slider update (Algorithm 1) are collected in Appendices~\ref{app:A} and~\ref{app:B}.

\section{Regularisation and constitutive criteria}\label{sec:criteria}

\subsection{Ideal Coulomb friction and tangential compliance (M0 and M1)}\label{sec:m0m1}

A positive tangent direction is chosen and retained throughout the contact history. The signed relative tangential displacement of the contacting surfaces is denoted by \(u_t\), with relative velocity \(v_t=\dot u_t\). For a sphere of mass \(m\), radius \(R\) and moment of inertia \(I\) moving on a stationary horizontal plane, \(v_t=v_x-\ell\omega_y\), where \(v_x\) is the centre velocity, \(\omega_y\) is the angular velocity and \(\ell\) is the instantaneous torque arm, equal to \(R\) for a rigid sphere. The tangential force acting on the sphere is taken as \(F_t=-q\), so that the mechanical power supplied to the contact is \(qv_t\). A non-negative normal load \(N(t)\ge0\) is prescribed, and the instantaneous friction limit is defined as \(q_{\max}(t)=\mu N(t)\) for a constant friction coefficient \(\mu\ge0\).

In this convention, the ideal Coulomb law, denoted M0, is expressed as the set-valued graph \citep{moreau1988}

\begin{equation}\label{eq:m0_coulomb}
q\in q_{\max}\partial|v_t|,\qquad
\partial|v_t|=
\begin{cases}
\{1\},&v_t>0,\\
[-1,1],&v_t=0,\\
\{-1\},&v_t<0.
\end{cases}
\end{equation}

Whenever relative sliding occurs (\(v_t\ne0\)), the supplied power is dissipated entirely as \(qv_t=q_{\max}|v_t|\). At rest, however, the contact resistance can balance an applied tangential load within \([-q_{\max},q_{\max}]\) without doing mechanical work. Consequently, changing the external load within the available friction limit alters the equilibrium resistance without changing the relative velocity, so no single-valued function of \(v_t\) alone can represent both equilibrium states. Whereas a rigid-body formulation determines the sticking resistance from global equations of motion and kinematic constraints, a compliant DEM formulation introduces an internal deformation variable to supply the missing state information locally.

To resolve the multivalued sticking condition locally, a tangential spring of constant stiffness \(k_t>0\) is introduced in series with the Coulomb slider, giving the elastic spring-slider law, denoted M1. Denoting the recoverable spring deformation by \(\xi\) and the signed gross slip by \(u_p\), kinematic compatibility and force equilibrium take the form

\begin{equation}\label{eq:m1_constitutive}
u_t=\xi+u_p,\qquad q=q_e=k_t\xi,\qquad
q_e\in q_{\max}\partial|\dot u_p|.
\end{equation}

Here the slider retains the graph in Eq.~\eqref{eq:m0_coulomb}, evaluated at its own slip rate \(\dot u_p\). This decomposition follows the elastoplastic analogy of frictional contact, which has long been used in combined finite/discrete element simulations \citep[e.g.][]{han2000}. During compliant sticking (\(\dot u_p=0\)), \(\dot\xi=v_t\) and the spring force records the displacement accumulated since the current elastic reference state was established. When the friction limit vanishes (\(q_{\max}=0\)), the slider sustains no resistance and admits an arbitrary slip rate.

\begin{figure}[t]
\centering
\includegraphics[width=\textwidth]{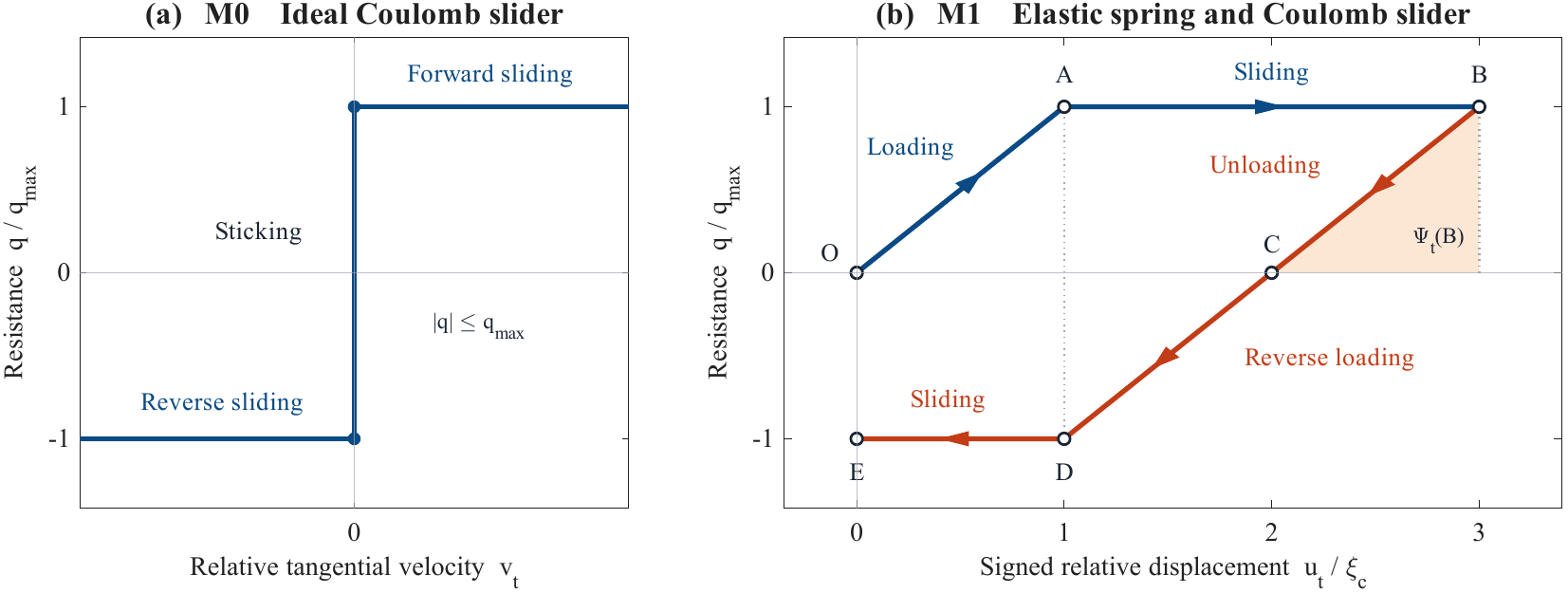}
\caption{(a) M0 admits an interval of sticking resistances at zero relative velocity. (b) M1 under displacement control at a constant friction limit, with $u_t/\xi_c$ increasing from 0 to 3 and returning to 0. The spring loads along OA, remains extended during AB, unloads along BC and loads in reverse along CD. Gross reverse slip occurs along DE. The shaded triangle is the energy recoverable at B in units of $q_{\max}\xi_c$.}
\label{fig:m0_m1}
\end{figure}

For a constant positive friction limit \(q_{\max}>0\), the critical elastic slip threshold is defined as \(\xi_c=q_{\max}/k_t\). Starting from an undeformed contact, monotonic loading follows the elastic segment OA in Figure~\ref{fig:m0_m1}(b) until \(\xi=\xi_c\), after which continued forward displacement is accommodated by gross slip along AB. When the imposed velocity reverses at B (at displacement \(u_B\)), the spring has no mechanism to lose its stored extension instantaneously, so the resistance unloads elastically according to

\begin{equation}\label{eq:m1_unloading}
q=q_{\max}+k_t(u_t-u_B),\qquad
0\le u_B-u_t\le 2\xi_c.
\end{equation}

As a result, the spring reaches zero force at C after a reverse travel \(\xi_c\), and an additional reverse travel \(\xi_c\) is required to initiate reverse sliding at D. The instant of zero velocity (B), the state of zero force (C) and the onset of reverse slip (D) are three distinct events. Measuring the subsequent displacement increment from B remains valid provided that the mobilised resistance \(q_{\max}\) at B is retained in Eq.~\eqref{eq:m1_unloading}.

For constant stiffness \(k_t\), the stored elastic energy \(\Psi_t\) and the local power balance follow directly from Eq.~\eqref{eq:m1_constitutive} as

\begin{equation}\label{eq:m1_energy_balance}
\Psi_t=\frac12 k_t\xi^2=\frac{q_e^2}{2k_t},\qquad
qv_t=\dot\Psi_t+q_{\max}|\dot u_p|.
\end{equation}

Along the sliding plateau AB at a constant friction limit, all incremental work is dissipated by gross slip while the spring retains the elastic energy \(\Psi_t(B)=q_{\max}^2/(2k_t)\). Vanishing incremental stiffness therefore coexists with finite stored energy, and holding the contacting bodies fixed at B preserves this stored energy indefinitely. Resetting \(\xi\) to zero when \(v_t\) vanishes would remove the shaded triangular area in Figure~\ref{fig:m0_m1}(b) without any corresponding displacement or specified dissipation mechanism.

Upon free release from B with a locked slider, a sphere with free rotation (\(m\dot v_x=-q\), \(I\dot\omega_y=\ell q\)) has a relative tangential mode of effective inertia \(m_t^*\) governed by

\begin{equation}\label{eq:m1_sticking_mode}
\frac{1}{m_t^*}=\frac1m+\frac{\ell^2}{I},\qquad
m_t^*\ddot\xi+k_t\xi=0.
\end{equation}

With \(\ell=R\) and \(I=\beta_I mR^2\), \(m_t^*=\beta_I m/(1+\beta_I)\), which equals \(2m/7\) for a homogeneous solid sphere, whereas suppressing rotation yields \(m_t^*=m\). When the lever arm varies in time, the relative acceleration includes the additional kinematic term \(-\dot\ell\omega_y\), so Eq.~\eqref{eq:m1_sticking_mode} characterises the fixed-geometry sticking mode. Upon release from B, the spring crosses the zero-force point C with speed \(q_{\max}/\sqrt{k_t m_t^*}\) and reaches the reverse yield threshold D at zero velocity, after which the restoring force drives the contact back towards C. Stored elastic and relative kinetic energy are therefore exchanged indefinitely between the two yield limits, and although M1 dissipates energy through gross slip along AB and DE, neither mechanism in Eq.~\eqref{eq:m1_constitutive} attenuates this oscillation.

\subsection{Behaviour in the stiff limit}\label{sec:stiff}

At a constant friction limit, both the yield displacement \(\xi_c\) and the maximum recoverable energy scale as \(k_t^{-1}\). The post-release speed amplitude decreases as \(k_t^{-1/2}\), whereas the natural sticking frequency \(\omega_t=\sqrt{k_t/m_t^*}\) increases as \(k_t^{1/2}\). Nevertheless, the contact resistance in this free release remains \(q_{\max}\cos(\omega_t t)\), so its force amplitude stays fixed at \(q_{\max}\) for every stiffness, even though the impulse over any finite time interval is bounded by \(2q_{\max}/\omega_t\) and vanishes as \(k_t\to\infty\).

These differing scaling laws explain why particle trajectories can converge towards the rigid Coulomb solution while the contact force continues to oscillate at the full friction limit. At the same time, they highlight a practical limitation of relying on stiffness alone: for a fixed explicit timestep, increasing \(k_t\) progressively reduces the number of samples per sticking period and destabilises the very oscillation introduced by the regularisation.

\subsection{Damping of the sticking mode and its coupling with gross slip}\label{sec:damping}

The elements introduced so far, and the dashpot added below, are combined as a rheological network. Throughout this paper, this term denotes an arrangement of idealised one-dimensional elements, namely springs, dashpots and Coulomb sliders, connected in series and in parallel between the two surfaces of the contact. Elements in series carry the same force and add their displacements, whereas elements in parallel share the same displacement and add their forces. The arrangement therefore determines the force carried and the velocity experienced by every element, including the velocity that drives a dashpot, and it is this property that distinguishes the friction laws compared below. In M1, for example, the spring and the slider are connected in series.

To attenuate the sticking oscillation, a linear viscous dashpot developing resistance \(q_d=c_t\dot\xi\) (with \(c_t\ge0\)) is placed in parallel with the tangential spring. As long as the slider remains locked, free release from B is governed by

\begin{equation}\label{eq:sticking_damped}
m_t^*\ddot\xi+c_t\dot\xi+k_t\xi=0,\qquad
\frac{\mathrm d}{\mathrm dt}\left(\frac12m_t^*\dot\xi^2+\Psi_t\right)
=-c_t\dot\xi^2.
\end{equation}

\begin{figure}[t]
\centering
\includegraphics[width=\textwidth]{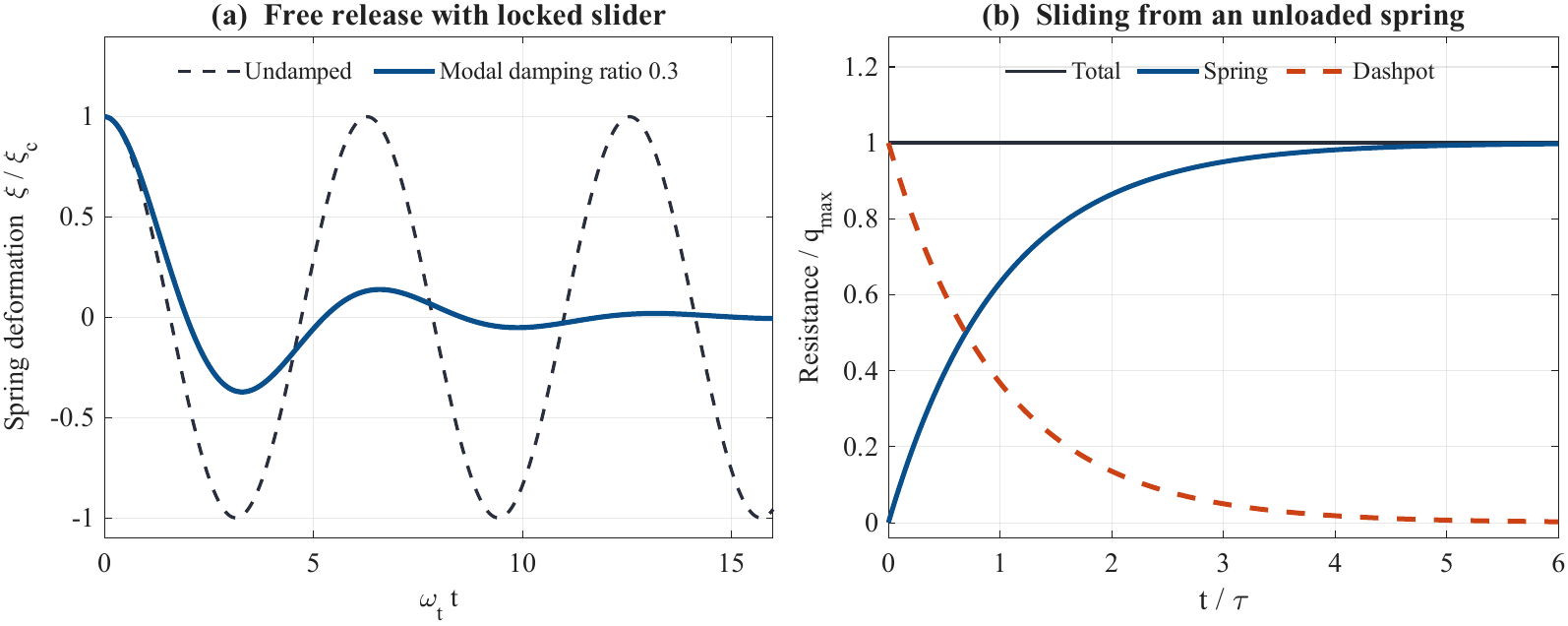}
\caption{Two analytical responses of a Kelvin-Voigt element in series with a slider at a constant friction limit. (a) Free motion from $\xi(0)=\xi_c$ and $\dot\xi(0)=0$ for zero damping and a modal damping ratio $c_t/(2\sqrt{k_t m_t^*})=0.3$. (b) Prescribed sliding from $\xi(0)=0$ with $c_tV/q_{\max}=2$. The spring and dashpot exchange the load without changing the resultant.}
\label{fig:kv_slider}
\end{figure}

At the instant of release the viscous force vanishes, and dissipation commences as the spring retracts. In an underdamped response, less kinetic energy remains upon crossing the zero-force point to reload the spring in the opposite direction, as illustrated in Figure~\ref{fig:kv_slider}(a).\footnote{The damping ratio of this sticking mode is \(c_t/(2\sqrt{k_t m_t^*})\). When \(c_t\) is specified through a nominal damping ratio \(\zeta_t\) based on the reduced translational mass \(m^*\), the realised modal damping ratio becomes \(\zeta_t\sqrt{m^*/m_t^*}\). For a sphere against a fixed wall (\(m^*=m\)), free rotation at \(\ell=R\) multiplies the nominal damping ratio by \(\sqrt{7/2}\), so a damping coefficient calibrated from one motion requires an explicit inertia convention before it can be transferred to another.}

While the slider remains locked, a dashpot spanning the entire spring-slider assembly experiences the same velocity as one spanning the spring alone. During sustained forward sliding of M1 at a constant friction limit, however, \(\dot\xi=0\) while \(\dot u_p=v_t\), so the incremental restoring stiffness along the sliding direction vanishes. If viscous damping is introduced solely to suppress the sticking oscillation in Eq.~\eqref{eq:sticking_damped}, switching it off during sustained sliding is mechanically defensible.

The onset of sliding does not, however, necessarily coincide with the cessation of spring deformation. In the C-SDS law of \citet{fuhrer2024}, represented by a Kelvin-Voigt element in series with a Coulomb slider, forward gross slip fixes the resultant at \(q_{\max}\), so that \(k_t\xi+c_t\dot\xi=q_{\max}\). Starting from an undeformed spring under a prescribed speed \(v_t=V>q_{\max}/c_t\) at a constant friction limit with \(c_t>0\), integrating this linear relation with relaxation time \(\tau=c_t/k_t\) yields

\begin{equation}\label{eq:m3_constant_speed}
q_e=q_{\max}(1-e^{-t/\tau}),\qquad
q_d=q_{\max}e^{-t/\tau},\qquad
\dot u_p=V-\frac{q_{\max}}{c_t}e^{-t/\tau}>0.
\end{equation}

Here the slider moves from the outset: initially the dashpot sustains the full resistance, and as the spring loads towards full mobilisation the viscous force decays exponentially. Elastic storage and viscous dissipation thus coexist throughout the transient even though the resultant tangential force remains constant (Figure~\ref{fig:kv_slider}(b)).

Under a decreasing normal load, the internal motion can reverse altogether. If positive slip continues while \(q_{\max}<q_e\), the spring retracts against the dashpot at rate \(\dot\xi=(q_{\max}-q_e)/c_t<0\), so the viscous resistance is negative although \(v_t>0\), while the dashpot still dissipates \(c_t\dot\xi^2\ge0\). Multiplying \(q_d\) by \(v_t\) would give the wrong sign, so the velocity across each individual element is essential for interpreting contact work.

\subsection{Two tiers of constitutive criteria}\label{sec:tiers}

Because a passive rheological network can sustain a spring force larger than its resultant tangential force, two baseline criteria (Tier I) are separated from an additional postulate governing recoverable shear (Tier II).

\begin{enumerate}
\def\labelenumi{\arabic{enumi}.}
\tightlist
\item
  \textbf{T1.1 Resultant admissibility:} enforcement of the Coulomb bound \(|q|\le q_{\max}\) on the total transmitted tangential resistance.
\item
  \textbf{T1.2 Energetic passivity:} the increase in stored elastic energy over an increment never exceeds the supplied mechanical work, with non-negative dissipative terms in the local work balance.
\end{enumerate}

In addition to Tier I, the stored-energy admissibility postulate \textbf{T2.1} is formulated as

\begin{equation}\label{eq:t21_elastic_bound}
|q_e|\le q_{\max}\quad\Longleftrightarrow\quad
\Psi_t\le\frac{q_{\max}^2}{2k_t}.
\end{equation}

Although the two force bounds coincide in M1, they become independent once viscous damping is present. For instance, the state \(q_e=q_{\max}\) and \(q_d=q_{\max}/2\) satisfies Eq.~\eqref{eq:t21_elastic_bound} while violating resultant admissibility, whereas \(q_e=2q_{\max}\) and \(q_d=-q_{\max}\) satisfies the resultant limit while storing four times the maximum elastic energy permitted in M1.

Tier II is not a consequence of Tier I. Passivity limits the change in stored energy over an increment, whereas Eq.~\eqref{eq:t21_elastic_bound} limits its instantaneous value relative to the current friction limit, so a passive network whose friction limit falls faster than its spring can relax satisfies Tier I while violating Tier II. Its adoption is therefore a modelling postulate, motivated in Section~\ref{sec:intro}, and the remainder of this paper examines the constitutive consequences of imposing it alongside the resultant bound.

Three further considerations guide the description of each update: unambiguous identification of the recoverable deformation, the irreversible gross slip and the velocity driving viscous dissipation; well-defined limits as damping vanishes, stiffness increases or the friction limit drops to zero, distinguishing fixed \(c_t\) from fixed \(\zeta_t\) (for which \(c_t\propto\sqrt{k_t}\)); and the behaviour at switching points and the propagation of history errors under repeated updates, distinct from the stability of the coupled explicit particle integrator.

\subsection{Continuous and incremental work}\label{sec:work}

Following the dissipativity framework of \citet{willems1972}, the elastic energy \(\Psi_t\) is adopted as the storage function and the contact power \(qv_t\) as the supply rate. Along a continuous trajectory, the local dissipation rate is defined as \(\mathcal D_t=qv_t-\dot\Psi_t\). Requiring \(\mathcal D_t\ge0\) is the isothermal reduced Clausius-Duhem inequality for the lumped element, with \(\Psi_t\) in the role of the free energy. Over a discrete step of duration \(\Delta t\) with prescribed increment \(\Delta u_t\), velocity \(v_t=\Delta u_t/\Delta t\), endpoint friction limit \(q_{\max}^{n+1}\) and spring increment \(\Delta\xi=\xi^{n+1}-\xi^n\), the endpoint storage inequality and elastic work identity are written as

\begin{equation}\label{eq:discrete_work_balance}
D_{\mathrm{loc}}=q^{n+1}\Delta u_t-\Delta\Psi_t\ge0,\qquad
q_e^{n+1}\Delta\xi=\Delta\Psi_t+D_a,\qquad
D_a=\tfrac12 k_t(\Delta\xi)^2.
\end{equation}

The second relation in Eq.~\eqref{eq:discrete_work_balance} is an exact algebraic identity: the non-negative term \(D_a\) originates solely from evaluating the spring force at the end of the step and appears even for a purely elastic spring. Its cumulative sum is therefore tracked separately from the cumulative viscous work \(W_v\), outer slip work \(W_{f,\mathrm{out}}\) and inner slip work \(W_{f,\mathrm{in}}\). A negative value of \(D_{\mathrm{loc}}\) directly violates the discrete step inequality, although its sign on one step neither determines the net work of a closed loading cycle nor implies that every positive term corresponds physically to heat. Furthermore, while local passivity constrains the constitutive update, overall stability of an explicit DEM simulation also depends on the time-integration scheme, particle inertia and timestep.

\section{Constitutive interpretation of existing damped laws}\label{sec:existing}

Two distinct modelling strategies for tangential damping are interpreted in this section. The first is followed by the conventional SDS models, denoted collectively by M2, in which the viscous resistance is prescribed algebraically as a function of the total relative velocity and the current spring state. Two representative variants are examined: slip-cut damping, denoted M2-SC (Section~\ref{sec:m2sc}), and independently bounded damping, denoted M2-IB (Section~\ref{sec:m2ib}).

\begin{figure}[t]
\centering
\includegraphics[width=\textwidth]{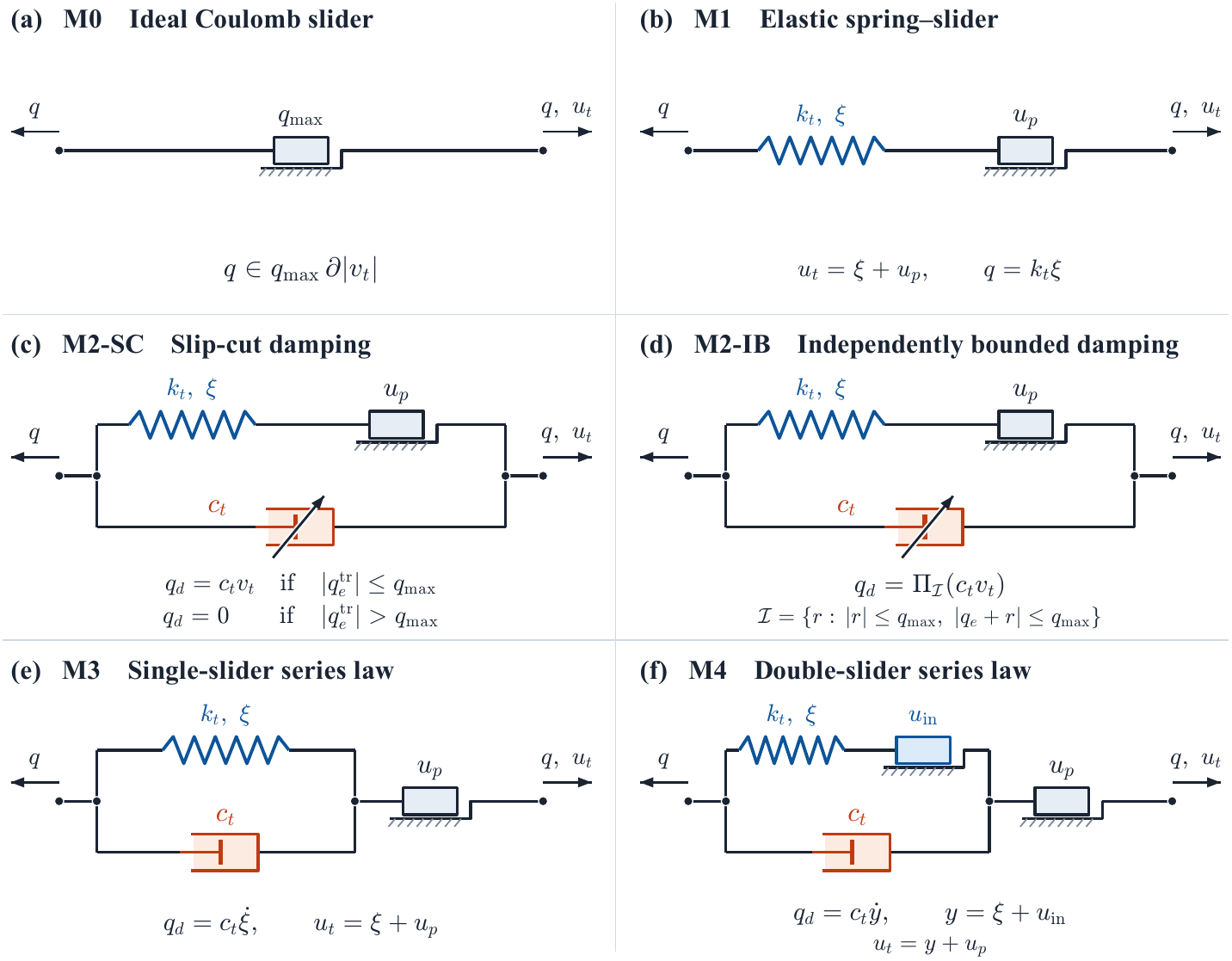}
\caption{Rheological representation of the six core models, drawn with symmetric two-terminal ports transmitting equal-and-opposite resistance $q$ and relative displacement $u_t$. Each sliding block has friction limit $q_{\max}$. (a) M0 is an ideal Coulomb slider. (b) M1 adds a spring in series. (c,d) The diagonal arrow marks a dashpot whose force is switched in M2-SC or projected onto an admissible interval in M2-IB. Both use the M1 spring return. (e) In M3 the dashpot spans the spring alone. (f) In M4 it spans the spring and inner slider together. The outer slider transmits the resultant in (e,f). The additional slider studied in Section~\ref{sec:p3} is omitted.}
\label{fig:rheology}
\end{figure}

In the second strategy, the velocity across the dashpot is determined internally by force equilibrium and kinematic compatibility within the rheological network. It is followed by the C-SDS law of \citet{fuhrer2024}, denoted M3 (Section~\ref{sec:m3}), and by the new double-slider law proposed in Section~\ref{sec:m4}, denoted M4. Figure~\ref{fig:rheology} represents these six laws, M0 to M4 with both M2 variants, as rheological networks. Whereas the dashpot spans the entire contact in M2-SC and M2-IB, the outer Coulomb slider lies outside the damped branch in M3 and M4, so that outer slip induces no dashpot motion.

Along smooth prescribed paths, the rate response of M2-SC and M2-IB is evaluated from the instantaneous velocity and the evolving M1 state, with one-sided limits at switching instants, whereas M3 and M4 are continuous rheological laws for which backward-Euler updates are also constructed. Imposed displacements are continuous and piecewise continuously differentiable, prescribed friction limits are non-negative with finite one-sided rates, and active branches are verified directly on each interval, without claiming general existence or uniqueness for continuous inclusions across discontinuous loads. The discrete results apply to prescribed increments and endpoint friction limits.

For the scalar discrete updates, let \(P_a(z)=\max(-a,\min(z,a))\) denote projection onto the closed interval \([-a,a]\), and let any force or friction limit written without a time index represent its endpoint value. Assigning the entire imposed increment \(\Delta u_t\) to compliant deformation defines the elastic, viscous and resultant trial forces

\begin{equation}\label{eq:trial_forces}
q_e^{\mathrm{tr}}=k_t(\xi^n+\Delta u_t),\qquad
q_d^{\mathrm{tr}}=c_t v_t,\qquad
q^{\mathrm{tr}}=q_e^{\mathrm{tr}}+q_d^{\mathrm{tr}}.
\end{equation}

In M1, the elastic trial is projected directly as \(q_e=P_{q_{\max}}(q_e^{\mathrm{tr}})\), yielding \(\xi^{n+1}=q_e/k_t\) and gross slip \(\Delta u_p=\Delta u_t-\Delta\xi\).

\subsection{Slip-cut damping (M2-SC)}\label{sec:m2sc}

The slip-cut formulation retains the M1 spring return and suppresses viscous damping whenever the elastic trial exceeds the current friction limit, so that

\begin{equation}\label{eq:m2sc_update}
q_e=P_{q_{\max}}(q_e^{\mathrm{tr}}),\qquad
q_d=\begin{cases}
c_t v_t,&|q_e^{\mathrm{tr}}|\le q_{\max},\\
0,&|q_e^{\mathrm{tr}}|>q_{\max},
\end{cases}
\qquad q=q_e+q_d.
\end{equation}

In network terms, the dashpot spans the whole contact but is switched off by the state of the spring. This restricts damping to the sticking role of Section~\ref{sec:damping}, as justified there for sustained slip at a constant friction limit, whereas elastic unloading on reversal restores the active dashpot.

Because the switching criterion tests the spring force alone, M2-SC bounds the spring force but not the resultant, which can overshoot \(q_{\max}\) during sticking. For a fresh contact moving forwards at \(v_0>0\) under \(q_{\max}>0\), let the dimensionless step and speed ratios be defined as \(\sigma_0=k_t v_0\Delta t/q_{\max}\) and \(h=c_t v_0/q_{\max}\). On the first step, Eq.~\eqref{eq:m2sc_update} yields \(q/q_{\max}=\sigma_0+h\) whenever \(\sigma_0\le1\) and unity otherwise. An overshoot therefore occurs whenever both \(\sigma_0\le1\) and \(\sigma_0+h>1\), and increasing the timestep can mask the peak simply by pushing the first elastic trial directly past yield.

At a zero friction limit with \(q_e^{\mathrm{tr}}=0\), the equality branch of Eq.~\eqref{eq:m2sc_update} also retains \(q_d=c_t v_t\), so the resultant violates T1.1 for any nonzero velocity; forcing zero resistance whenever \(q_{\max}=0\), or omitting open contacts from evaluation, constitutes a separate rule. This convention is retained here to expose the consequence of testing only the spring force.

Moreover, a brief overshoot interval can transmit a finite impulse. If the spring loads monotonically from zero to \(\xi_c\) at a constant friction limit while the sticking branch remains active, the continuous viscous impulse over this interval is \(c_t\int\dot\xi\,\mathrm dt=c_t q_{\max}/k_t\) (the excess impulse above the Coulomb bound is slightly smaller because the spring initially contributes less than \(q_{\max}\)). Reducing the timestep resolves this interval more accurately, but it cannot remove the force discontinuity at a nonzero yield velocity.

\subsection{Independently bounded damping (M2-IB)}\label{sec:m2ib}

When both the elastic and viscous contributions are required to draw from the available friction limit, the permissible viscous resistance depends on the current elastic mobilisation. In M2-IB, the M1 spring return is performed first, after which the trial viscous force is projected onto the intersection of its own independent bound and the resultant bound:

\begin{equation}\label{eq:m2ib_update}
q_e=P_{q_{\max}}(q_e^{\mathrm{tr}}),\qquad
q_d=\Pi_{\mathcal I}(q_d^{\mathrm{tr}}),\qquad
\mathcal I=[-q_{\max},q_{\max}]
\cap[-q_{\max}-q_e,q_{\max}-q_e].
\end{equation}

Here \(\Pi_{\mathcal I}\) denotes Euclidean projection onto \(\mathcal I\). Because \(0\in\mathcal I\), projection can only attenuate the trial viscous force without reversing its sign, ensuring \(q_d\Delta u_t\ge0\) while guaranteeing that \(q_e\), \(q_d\) and \(q\) all remain within \([-q_{\max},q_{\max}]\). At a constant friction limit, the resulting force is continuous and piecewise linear in the two trial components. During forward loading with \(q_e\ge0\) and \(v_t>0\), Eq.~\eqref{eq:m2ib_update} reduces to \(q_d=\min(c_t v_t,q_{\max}-q_e)\), so the permissible viscous resistance shrinks continuously to zero as the spring approaches full mobilisation and M2-IB recovers the sustained sliding resistance of M2-SC without an abrupt cut. During reversal, the viscous force opposes the existing spring force, and enforcing the resultant constraint alone would then admit \(|q_d|>q_{\max}\), which is excluded by the independent bound.

An important kinematic feature of M2-IB is its allocation of displacement: prior to elastic yield, the spring absorbs the entire imposed increment even when the \emph{resultant} resistance is already saturated at \(q_{\max}\). A fully mobilised resultant therefore does not imply gross slip in M2-IB, whereas the series constructions below allocate the same total resistance differently. M2-IB satisfies both T1.1 and Eq.~\eqref{eq:t21_elastic_bound} by projection, but each bound is imposed on a force rather than arising from a mechanical element, and its dashpot is driven by the total relative velocity. The update alone therefore does not determine the internal state that a network realising it would carry, as P3 demonstrates in Section~\ref{sec:p3}.

\subsection{Continuous spring-dashpot-slider law (M3)}\label{sec:m3}

In the continuous spring-dashpot-slider law (C-SDS; \citealp[Section~2.1]{fuhrer2024}), the dashpot opposes only changes in the recoverable spring deformation. Expressed in the present resisting-force convention, the scalar governing relations take the form

\begin{equation}\label{eq:m3_constitutive}
v_t=\dot\xi+\dot u_p,\qquad
q=q_e+q_d=k_t\xi+c_t\dot\xi,\qquad
q\in q_{\max}\partial|\dot u_p|.
\end{equation}

The correspondence with the vector form of \citet{fuhrer2024} is verified in Appendix~\ref{app:csds}. Since the outer slider sustains the entire resultant, \(|q|\le q_{\max}\) holds identically, and the power balance of \citet[Eq.~11]{fuhrer2024} takes the non-negative form

\begin{equation}\label{eq:m3_dissipation}
\mathcal D_t=(q_e+q_d)(\dot\xi+\dot u_p)-q_e\dot\xi
=c_t\dot\xi^2+q_{\max}|\dot u_p|\ge0.
\end{equation}

Returning to the constant-speed sliding example of Eq.~\eqref{eq:m3_constant_speed} highlights the kinematic contrast with M2-IB. In M2-IB, the spring force grows linearly at rate \(k_t V\) and reaches \(q_{\max}\) in finite time \(\xi_c/V\), whereas in M3 the outer slider moves immediately and the spring approaches full mobilisation only asymptotically. Although both laws transmit \(q=q_{\max}\) from the outset, imposing a displacement hold partway through mobilisation immediately reveals the heavier spring loading in M2-IB.

During continued positive sliding at a variable friction limit, setting \(q=q_{\max}(t)\) in Eq.~\eqref{eq:m3_constitutive} leads to the first-order relaxation equation

\begin{equation}\label{eq:m3_relaxation}
\tau\dot q_e+q_e=q_{\max}(t).
\end{equation}

By Eq.~\eqref{eq:m3_relaxation}, a spring force exceeding \(q_{\max}(t)\) relaxes only on the scale \(\tau\), retracting against the dashpot as described in Section~\ref{sec:damping}, and is fully consistent with both equilibrium and the passivity balance in Eq.~\eqref{eq:m3_dissipation}. A sufficiently rapid drop in normal load can therefore leave the spring substantially extended even when the resultant has fallen to zero.

A retained rheological element would continue to relax, whereas deleting the contact at that instant in a DEM simulation removes the remaining elastic energy with the cleared history, so energy dissipated prior to opening and energy discarded upon contact deletion are distinct quantities. Evaluating the law at a zero friction limit, recording the energy at the last positive overlap and deleting the contact history are likewise three distinct operations, and the energies reported in Section~\ref{sec:paths} are evaluated before deletion. The limiting conventions for vanishing damping, contact opening and history deletion are set out in Appendix~\ref{app:limits}.

\subsection{Classification and the unoccupied combination}\label{sec:classification}

The interpretation places each damped law according to two attributes: the origin of the dashpot velocity, and whether both T1.1 and Eq.~\eqref{eq:t21_elastic_bound} hold for every history. All the damped updates considered, including M4 of Section~\ref{sec:m4}, are locally passive (Appendix~\ref{app:A}), so T1.2 does not discriminate between them. Table~\ref{tab:classification} summarises the result. The cell combining a dashpot velocity determined by the rheological network with both tiers of criteria is unoccupied: among the laws considered, M3 is the only one whose dashpot velocity follows from the network, and it satisfies Tier I but not Tier II.

Other correction rules examined by \citet{fengliang2027} retain viscous drag during sliding (M2-PD), reset the spring when correcting the resultant (M2-ER), preserve the elastic trial where possible while reducing or suppressing damping (M2-SP) or retain the trial damping force while capping the resultant (M2-DP). These rules also prescribe the viscous force algebraically and therefore belong to the first row. \citet[Eq.~(20)]{luding2008} adjusts the spring history to accommodate the retained viscous force during sliding, a precedent for the correction principle of M2-DP, although his separate static and dynamic thresholds preclude complete algorithmic identity.

\begin{table}[t]
\centering
\small
\caption{Classification of the damped laws considered here by the origin of the dashpot velocity and by the criteria satisfied for every history (Sections~\ref{sec:m2sc}--\ref{sec:m3}). The algebraic laws are classified as discrete update rules, and M3 as a continuous law with backward-Euler updates. All three laws are locally passive (T1.2, Appendix~\ref{app:A}).}
\label{tab:classification}
\begin{tabular}{@{}>{\raggedright\arraybackslash}m{0.26\textwidth}>{\raggedright\arraybackslash}m{0.34\textwidth}>{\raggedright\arraybackslash}m{0.32\textwidth}@{}}
\toprule
Dashpot velocity & One bound only (opposite failures) & Both T1.1 and T2.1 \\
\midrule
Algebraic, from total velocity & M2-SC (spring force bounded, resultant can overshoot) & M2-IB (all forces bounded by projection) \\
\addlinespace
From network kinematics & M3 (resultant bounded, spring force can exceed the friction limit) & \multicolumn{1}{>{\centering\arraybackslash}m{0.32\textwidth}@{}}{\textbf{\large ?}\textsuperscript{\,a}} \\
\bottomrule
\end{tabular}

\smallskip
\begin{minipage}{0.92\textwidth}
\footnotesize\raggedright \textsuperscript{a}\,Unoccupied by the laws considered. The cell is filled by the new double-slider law M4 proposed in Section~\ref{sec:m4}.
\end{minipage}
\end{table}

The classification is relative to the Tier II postulate and to the laws considered here, so the unoccupied cell records a gap within this set rather than a claim about all contact laws. Filling it requires a dashpot whose velocity follows from the rheological network, as in M3, together with a bound on the spring force that does not depend on the opposing viscous force. The next section proposes a new law of this kind. The three-slider network of Section~\ref{sec:p3}, which adds a bound on the viscous force to M4, would occupy the same cell.

\section{The double-slider contact law}\label{sec:m4}

\subsection{Formulation and choice of thresholds}\label{sec:m4form}

As a contact unloads, part of the area sustaining tangential shear may disengage. Under the Tier II postulate in Eq.~\eqref{eq:t21_elastic_bound}, the remaining contact can sustain at most the current friction limit as recoverable shear, even when an opposing viscous force could balance a larger spring force. The postulate constrains an internal state variable whose magnitude cannot be inferred from the transmitted resultant alone. In the purely elastic reference problem the resultant is bounded by local Coulomb friction (Section~\ref{sec:intro}). At finite viscosity M3 still bounds the resultant instantaneously, while an excess spring force relaxes on the scale \(\tau\) after the friction limit is held fixed.

For this purpose, an inner slider is introduced in series with the tangential spring of M3 while the dashpot remains across the entire compliant branch, as shown by the rheological network of M4 in Figure~\ref{fig:rheology}(f), giving the extended Kelvin-Voigt topology noted in Section~\ref{sec:intro} \citep[Fig.~2b]{yang2025}. The outer Coulomb slider of M3 is retained in series, so outer slip bypasses the dashpot while inner slip contributes to its rate.

The construction also differs from viscoplastic regularisations \citep{simo1998}. Perzyna-type models relate the rate of plastic flow to the overstress above the yield limit, and Duvaut-Lions-type models relax the stress towards the rate-independent solution. In a scalar linear setting both place a dashpot in parallel with the slider alone, the pair acting in series with the elastic spring. Here the dashpot spans the complete elastoplastic branch, so both sliders remain rate independent and the viscous force depends on the total compliant velocity. M4 is therefore a two-mechanism network in which a common friction limit bounds two different forces, the spring force and the transmitted resultant.

Denoting the inner slip by \(u_{\mathrm{in}}\) and the total deformation across the compliant branch by \(y\), and initially allowing distinct inner and outer thresholds, the constitutive equations are written as

\begin{equation}\label{eq:m4_kinematics_forces}
u_t=y+u_p,\qquad y=\xi+u_{\mathrm{in}},\qquad
q_e=k_t\xi,\qquad q_d=c_t\dot y,\qquad q=q_e+q_d,
\end{equation}

\begin{equation}\label{eq:m4_sliders}
q_e\in q_{\max}^{\mathrm{in}}\partial|\dot u_{\mathrm{in}}|,\qquad
q\in q_{\max}^{\mathrm{out}}\partial|\dot u_p|.
\end{equation}

In this rheological network, the inner slider sustains only the spring force \(q_e\) whereas the outer slider sustains the resultant tangential force \(q\). Combining \(qv_t=q\dot y+q\dot u_p\) with \(q_e\dot y=\dot\Psi_t+q_e\dot u_{\mathrm{in}}\) yields the exact dissipation rate

\begin{equation}\label{eq:m4_dissipation}
\mathcal D_t=c_t\dot y^2+
q_{\max}^{\mathrm{in}}|\dot u_{\mathrm{in}}|+
q_{\max}^{\mathrm{out}}|\dot u_p|\ge0.
\end{equation}

The dashpot velocity \(\dot y\) is dictated directly by the branch topology in Figure~\ref{fig:rheology}(f). Substituting \(c_t\dot\xi\) while keeping the dashpot across \(y\) would introduce the mixed power term \(c_t\dot\xi\dot y\), whose sign is not guaranteed non-negative by kinematics alone. Under Eq.~\eqref{eq:m4_kinematics_forces}, the spring can retract while the inner slider slips by an equal and opposite amount. When \(\dot y=0\), the dashpot offers no resistance to this elastic release, which constitutes the central mechanical departure from M3.

Setting \(q_{\max}^{\mathrm{out}}=q_{\max}\) determines the inner threshold uniquely from two physical requirements. Choosing \(q_{\max}^{\mathrm{in}}>q_{\max}\) permits spring forces exceeding \(q_{\max}\) during unloading, violating Eq.~\eqref{eq:t21_elastic_bound}. Conversely, choosing \(q_{\max}^{\mathrm{in}}<q_{\max}\) admits a Bingham-like low-speed viscoplastic sliding state with \(\dot\xi=\dot u_p=0\), \(\dot u_{\mathrm{in}}=V>0\) and \(q=q_{\max}^{\mathrm{in}}+c_t V<q_{\max}\), reaching the full Coulomb resistance \(q_{\max}\) only above speed \((q_{\max}-q_{\max}^{\mathrm{in}})/c_t\). Requiring both Eq.~\eqref{eq:t21_elastic_bound} for every history and full Coulomb mobilisation during steady sliding at arbitrarily small positive speed therefore selects equal thresholds within Eqs.~\eqref{eq:m4_kinematics_forces}--\eqref{eq:m4_sliders}.

Accordingly, \(q_{\max}^{\mathrm{in}}=q_{\max}^{\mathrm{out}}=q_{\max}\) is adopted hereafter, so that the same friction coefficient governs both sliders without introducing an additional parameter (unlike the static-dynamic extension of C-SDS by \citealp{wolf2025}, where the state of a single slider selects between two coefficients). While this parsimony leaves no separate parameter to adjust demobilisation independently, it follows directly from \(q_d=q-q_e\) that \(|q_d|\le2q_{\max}\). Co-directed elastic and viscous forces already satisfy \(|q_d|\le q_{\max}\), whereas the factor of two becomes relevant under opposition and is attained in Section~\ref{sec:p3}.

\subsection{Activation, passivity and equivalence of the updates}\label{sec:m4equiv}

For a backward-Euler increment with discrete viscous stiffness \(b=c_t/\Delta t\), the M3 update is solved first, including any return of the resultant to the outer limit. The resulting transmitted force and candidate spring force are obtained as

\begin{equation}\label{eq:m3_be_candidate}
q^{(3)}=P_{q_{\max}^{n+1}}(q^{\mathrm{tr}}),\qquad
q_e^{(3)}=\frac{b k_t\xi^n+k_t q^{(3)}}{k_t+b}.
\end{equation}

\textbf{Proposition 1 (inner-slider activation).} For \(b>0\) and equal inner and outer friction limits at the endpoint, the inner slider in the backward-Euler update of M4 activates if and only if \(|q_e^{(3)}|>q_{\max}^{n+1}\).

An important feature of Proposition 1 is that the activation test evaluates the spring force \emph{after} the M3 resultant has been projected onto the outer limit. The raw elastic predictor \(q_e^{\mathrm{tr}}\) may exceed \(q_{\max}^{n+1}\) substantially during ordinary sliding without triggering inner slip. Conversely, a reduction in the friction limit need not activate the inner slider if the spring has already retracted sufficiently.

\textbf{Corollary (non-decreasing friction limit).} Because \(q_e^{(3)}\) in Eq.~\eqref{eq:m3_be_candidate} is a convex combination of \(k_t\xi^n\) and \(q^{(3)}\), whenever \(|k_t\xi^n|\le q_{\max}^n\le q_{\max}^{n+1}\) both quantities lie inside \([-q_{\max}^{n+1},q_{\max}^{n+1}]\). For \(b>0\), induction therefore establishes that M3 and M4 coincide from any admissible initial state under every non-decreasing sequence of friction limits, including repeated reversals along a fixed tangent. The corresponding equivalence under direction changes in an isotropic tangent plane is proved in Section~\ref{sec:3dequiv}. At \(b=0\), both laws recover the M1 force and elastic state, while the partition of slip between the two M4 sliders follows the vanishing-viscosity limit derived in Section~\ref{sec:viscsel}.

Appendix~\ref{app:A} establishes Proposition 1 and verifies discrete local passivity for all five compliant updates, and Algorithm 1 in Appendix~\ref{app:algorithm} summarises the complete M4 update. For M4, the exact incremental work balance takes the form

\begin{equation}\label{eq:m4_discrete_work}
D_{\mathrm{loc}}=D_a+b(\Delta y)^2+
q_{\max}^{n+1}(|\Delta u_{\mathrm{in}}|+|\Delta u_p|).
\end{equation}

This identity applies to arbitrary finite increments, including steps taken across an abrupt drop in the friction limit, whereas the continuous power balances above apply along regular segments of a path and the work attributed to an unresolved jump depends on how the discontinuity is crossed. Table~\ref{tab:six_laws} summarises the six laws.

\begin{table}[t]
\centering
\small
\caption{Six tangential laws at a single contact. The fourth column lists forces guaranteed to lie within the Coulomb interval. The steady state refers to continued forward motion at fixed positive friction limit. The last column concerns the spring before any history deletion.}
\label{tab:six_laws}
\begin{tabular}{@{}>{\raggedright\arraybackslash}p{0.09\textwidth}>{\raggedright\arraybackslash}p{0.11\textwidth}>{\raggedright\arraybackslash}p{0.17\textwidth}>{\raggedright\arraybackslash}p{0.14\textwidth}>{\raggedright\arraybackslash}p{0.11\textwidth}>{\raggedright\arraybackslash}p{0.24\textwidth}@{}}
\toprule
Model & Stored variable & Dashpot velocity & Forces bounded for every history & Steady resistance & Spring on unloading \\
\midrule
M0 & None & None & \(q\) & \(q_{\max}\) & No storage \\
M1 & \(\xi\) & None & \(q,q_e\) & \(q_{\max}\) & Follows the elastic bound \\
M2-SC & \(\xi\) & \(v_t\) in sticking & \(q_e\) & \(q_{\max}\) & As M1 \\
M2-IB & \(\xi\) & \(v_t\) with limited force & \(q,q_e,q_d\) & \(q_{\max}\) & As M1 \\
M3 & \(\xi\) & \(\dot\xi\) & \(q\) & \(q_{\max}\) & Retraction can lag the friction limit \\
M4 & \(\xi\) & \(\dot y\) & \(q,q_e\) & \(q_{\max}\) & Inner slip limits storage \\
\bottomrule
\end{tabular}
\end{table}

\section{Loading paths that discriminate the laws}\label{sec:paths}

To compare the laws under identical kinematics without feedback from particle inertia, we consider an initially fully mobilised spring with \(q_e(0)=q(0)=Q\), where \(Q=q_{\max}(0)>0\) and the initial viscous resistance vanishes (the symbol \(Q\) is reserved for this section). Along each path, the relative motion and friction limit are prescribed independently so that differences in transmitted force cannot alter the imposed history. All energies reported below precede contact deletion, and the closed-form expressions correspond to continuous prescribed-path predictions, whose finite-step counterparts are given in Appendix~\ref{app:finite}.

The three paths idealise events that occur in DEM simulations: P1 the normal unloading of a contact that is already sliding, as in an oblique impact, P2 a fluctuation of normal force without loss of contact, as in a sheared or vibrated assembly, and P3 a reversal of tangential velocity during contact.

\subsection{Path P1: complete unloading at fixed tangential displacement}\label{sec:p1}

The first path tests how elastic energy stored at full mobilisation is released when the normal load disappears without further tangential motion. The total displacement \(u_t\) is held fixed while the friction limit decreases linearly as \(q_{\max}(t)=Q(1-t/T)\) for \(0\le t\le T\). In M3, the spring begins to retract as the friction limit falls; kinematic compatibility requires \(\dot u_p=-\dot\xi\), and solving Eq.~\eqref{eq:m3_relaxation} yields

\begin{equation}\label{eq:p1_m3_solution}
q^{(3)}(t)=q_{\max}(t),\qquad
q_e^{(3)}(t)=q_{\max}(t)+\frac{Q\tau}{T}(1-e^{-t/\tau}).
\end{equation}

Since \(\dot u_p=Q(1-e^{-t/\tau})/(k_tT)>0\) for \(t>0\), the outer slider moves even though the total displacement is fixed, and the released stored energy is balanced exactly by viscous dissipation and outer slip work.

In M4, by contrast, the solution is obtained as \(\dot y=\dot u_p=0\), \(\dot u_{\mathrm{in}}=-\dot\xi=Q/(k_tT)\) and \(q_e^{(4)}=q^{(4)}=q_{\max}(t)\), so the inner slider accommodates the entire elastic release without moving the dashpot. Although both laws receive zero tangential work and transmit the same resistance throughout unloading, their remaining elastic energy fractions at normalised ramp duration \(s=T/\tau\) differ sharply:

\begin{equation}\label{eq:p1_energy_fractions}
\frac{\Psi_t^{(3)}(T)}{\Psi_t(0)}=
\left(\frac{1-e^{-s}}{s}\right)^2,\qquad
\frac{\Psi_t^{(4)}(T)}{\Psi_t(0)}=0.
\end{equation}

The M3 fraction approaches unity as \(s\to0^+\) and decays as \(s^{-2}\) for slow ramps, with \(0.39958\) remaining at \(T=\tau\) (Figure~\ref{fig:p1_p2}, left), so the divergence is greatest when the friction limit vanishes faster than the spring can retract against the dashpot.

Values of \(s\) of order one arise for ordinary contact parameters. Equation~\eqref{eq:m3_relaxation} holds whenever the outer slider slips forwards, so Eqs.~\eqref{eq:p1_m3_solution} and \eqref{eq:p1_energy_fractions} apply to any linear decrease of the friction limit from \(q_e(0)=Q\) during sustained forward outer slip, not only at fixed displacement. For undamped linear normal contact, the normal force falls from its maximum to zero in \(T=\pi/(2\omega_n)\) with \(\omega_n=\sqrt{k_n/m^*}\), whereas the nominal convention \(c_t=2\zeta_t\sqrt{k_t m^*}\) gives \(\tau=2\zeta_t/(\sqrt{\kappa_t}\,\omega_n)\) with \(\kappa_t=k_t/k_n\). Hence

\[
s=\frac{T}{\tau}=\frac{\pi\sqrt{\kappa_t}}{4\zeta_t},
\]

so the unloading time is about \(2.6\tau\) for \(\kappa_t=1\) and \(\zeta_t=0.3\). A fully mobilised M3 spring subjected to the linear P1 ramp of this duration retains about one eighth of its initial energy at opening, whereas M4 retains none. If instead the contact slides forwards throughout an undamped linear normal impact, so that \(q_{\max}(t)=Q\sin(\omega_n t)\) over \(0\le t\le\pi/\omega_n\) with \(q_e(0)=0\), integrating Eq.~\eqref{eq:m3_relaxation} over the whole contact gives

\[
\frac{q_e(\pi/\omega_n)}{Q}=\frac{\tilde{\tau}\left(1+e^{-\pi/\tilde{\tau}}\right)}{1+\tilde{\tau}^2},\qquad \tilde{\tau}=\omega_n\tau=\frac{2\zeta_t}{\sqrt{\kappa_t}}.
\]

For the same parameters the spring holds only \(0.77Q\) at peak normal load, yet it retains about 20\% of \(Q^2/(2k_t)\) at opening, independently of the incidence angle once sliding is sustained. These single-contact estimates indicate the parameter regime only, since the fraction retained in an assembly also depends on the history of the friction limit and on the elastic state at peak normal load. The finite-step partition of the M4 release between \(D_a\) and inner slip is given in Appendix~\ref{app:finite}.

\subsection{Path P2: partial unloading and reloading without separation}\label{sec:p2}

Because the unloading force record cannot reveal the remaining elastic energy, a second path exposes it through the final resistance without contact separation. Unloading is halted at \(\lambda Q\) (with \(0<\lambda<1\)), after which the friction limit is restored linearly to \(Q\). Each ramp has duration \(T\) and slope magnitude \(r=(1-\lambda)Q/T\), while \(u_t\) remains fixed throughout. History dependence of friction under variable normal load has been investigated through partial-slip solutions \citep{aleshin2012}, stick-slip transitions in mechanical joints \citep{yangbd1998}, generalised Iwan models \citep{rajaei2014} and vector bristle models \citep{colantonio2022}. Here, P2 isolates a single constitutive choice: with the same initial mobilisation, stiffness, damping coefficient, motion and history of the friction limit, the difference in final resistance between M3 and M4 directly measures the consequence of bounding recoverable shear.

During the descending ramp, Eq.~\eqref{eq:p1_m3_solution} applies with \(Q/T\) replaced by \(r\) and \(q_{\max}=Q-rt\). Once again M4 transmits the same resultant force while its spring retracts to \(\lambda Q/k_t\). When the friction limit subsequently increases, both sliders lock immediately, the dashpot remains stationary and the resultant tangential force stays constant at \(\lambda Q\) throughout reloading.

In M3, however, the spring force still exceeds the reduced friction limit at the turning point. Writing \(t'=t-T\) during reloading and denoting the force excess by \(g=q_e-q_{\max}\), the spring continues to retract while \(g>0\), the outer slider continues to move forwards and the resultant rises alongside the increasing friction limit. The excess satisfies the linear relation

\begin{equation}\label{eq:p2_excess_evolution}
\dot g+g/\tau=-r,\qquad g(0)=r\tau(1-e^{-s}),\qquad
g(t')=r\tau\big[(2-e^{-s})e^{-t'/\tau}-1\big].
\end{equation}

The outer slider locks when \(g\) vanishes, at \(t'_{\mathrm{lock}}=\tau\ln(2-e^{-s})\). Because \(2\cosh s>2\) implies \(1<2-e^{-s}<e^s\) for all \(s>0\), this locking instant always lies strictly within the reloading ramp. Thereafter both the spring and the resultant retain the value attained at locking, so the final resistances are expressed as

\begin{equation}\label{eq:p2_final_resistance}
\frac{q^{(4)}_{\mathrm{final}}}{Q}=\lambda,\qquad
\frac{q^{(3)}_{\mathrm{final}}-q^{(4)}_{\mathrm{final}}}{Q}
=\frac{1-\lambda}{s}\ln(2-e^{-s}).
\end{equation}

\begin{figure}[t]
\centering
\includegraphics[width=\textwidth]{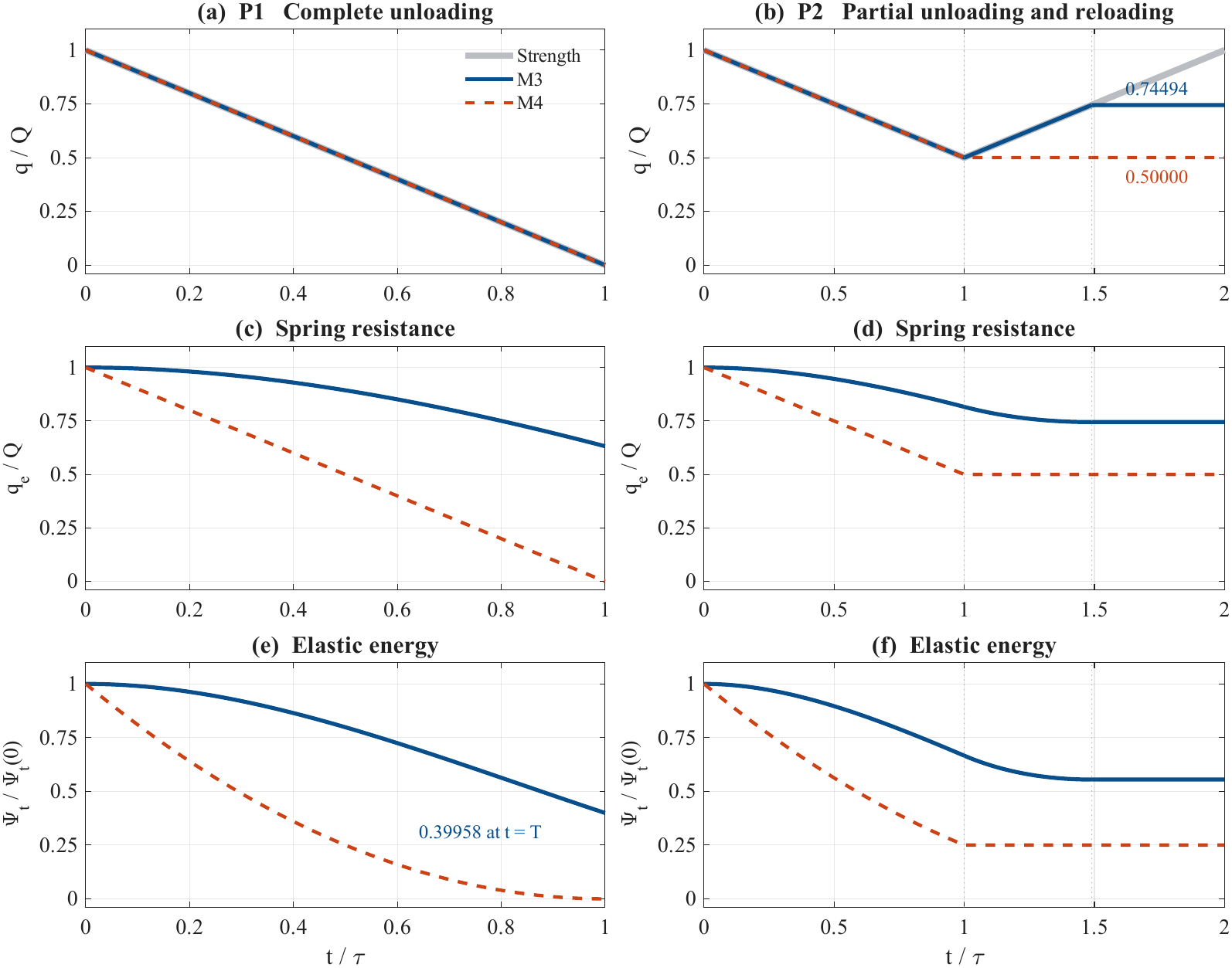}
\caption{P1 (left) and P2 (right), from $q_e=q=Q$ at fixed $u_t$. Each linear ramp lasts $\tau$. In P1 the friction limit falls to zero. In P2 it falls to $Q/2$ and returns to $Q$. The grey curves in (a,b) give the prescribed friction limit. Both resultants coincide with the friction limit throughout the descending ramp. In P2 the minimum occurs at $t/\tau=1$ and the M3 outer slider locks at $t/\tau=1+\ln(2-e^{-1})\simeq1.490$. The difference between the final forces is determined by the spring deformation retained at locking.}
\label{fig:p1_p2}
\end{figure}

This separation approaches \(1-\lambda\) for fast ramps and vanishes for slow ones. With \(\lambda=1/2\) and \(T=\tau\), the final resistance equals \(0.74494Q\) in M3 and \(0.50000Q\) in M4 (Figure~\ref{fig:p1_p2}, right). During the initial stage of reloading, the M3 spring force decreases while the resultant tangential force increases, because the opposing viscous force decays faster than the spring force relaxes. The observable difference therefore persists after the dashpot has come to rest, without any intervening loss of contact.

Because \(\ln(2-e^{-s})\) is concave and vanishes at \(s=0\), the separation decreases monotonically with the ramp duration, and it increases linearly with the unloading depth \(1-\lambda\). Its sensitivity to errors in the ramp duration and the relaxation time is derived in Appendix~\ref{app:p2sens}. It requires full initial mobilisation: if the initial spring force is positive but does not exceed \(\lambda Q\), neither law releases the spring and the distinction vanishes. Establishing the initial elastic state is therefore just as critical as selecting the ramp duration.

\subsection{Path P3: rapid reversal and arrest}\label{sec:p3}

The third path is designed so that M3 and M4 coincide, isolating instead the rules that bound viscous resistance and the state information revealed by a subsequent stop. The friction limit is held at \(Q\) and a reverse velocity \(v_t=-V\) is imposed at \(t=0^+\), with \(c_tV>2Q\) so that reverse outer slip begins immediately in M3 and M4. The normalised reverse travel is defined as \(x=k_t Vt/Q\); the instantaneous velocity jump isolates the one-sided force response at \(t=0^+\) without introducing any discontinuity in spring deformation.

For M2-IB, the spring retracts along the M1 unloading line until reverse yield is reached. Over \(0\le x\le1\), the opposing dashpot saturates at \(-Q\), after which the resultant bound progressively attenuates the viscous force once the spring changes sign. Applying Eq.~\eqref{eq:m2ib_update} yields the piecewise response

\begin{equation}\label{eq:p3_m2ib_response}
\left(\frac{q_e}{Q},\frac{q_d}{Q},\frac qQ\right)=
\begin{cases}
(1-x,-1,-x),&0\le x\le1,\\
(1-x,x-2,-1),&1\le x\le2,\\
(-1,0,-1),&x\ge2.
\end{cases}
\end{equation}

The resultant therefore drops from \(Q\) to zero at reversal and decreases linearly with travel until reaching \(-Q\), while the initial plateau over the first unit of reverse travel resides in the viscous component. In M3 and M4, by comparison, the outer slider yields immediately in reverse at \(q=-Q\), and the exact solution takes the form

\begin{equation}\label{eq:p3_m3_m4_response}
\frac{q_e}{Q}=2e^{-t/\tau}-1,\qquad
\frac{q_d}{Q}=-2e^{-t/\tau},\qquad
\dot u_p=-V+\frac{2Q}{c_t}e^{-t/\tau}<0.
\end{equation}

Because the spring force remains inside \([-Q,Q]\), the inner slider of M4 stays locked throughout. At \(t=0^+\), the dashpot sustains \(-2Q\), attaining the bound established in Section~\ref{sec:m4form}, and the spring changes sign at \(t=\tau\ln 2\) and approaches reverse saturation asymptotically.

To test whether the independent viscous bound of M2-IB can be realised within the series network, a third slider with friction limit \(Q\) is placed in series with the dashpot across the branch displacement \(y\) of M4. This addition stores no energy and leaves P1 and P2 unaltered, because \(\dot y=0\) in M4 throughout unloading and reloading. The kinematics are derived in Appendix~\ref{app:threeslider}: the outer slider remains locked until the spring crosses zero at \(t_1=Q/(k_tV)\), after which

\begin{equation}\label{eq:p3_three_slider}
\frac{q_e}{Q}=-\big(1-e^{-(t-t_1)/\tau}\big),\qquad
\frac{q_d}{Q}=-e^{-(t-t_1)/\tau},\qquad q=-Q.
\end{equation}

\begin{figure}[t]
\centering
\includegraphics[width=\textwidth]{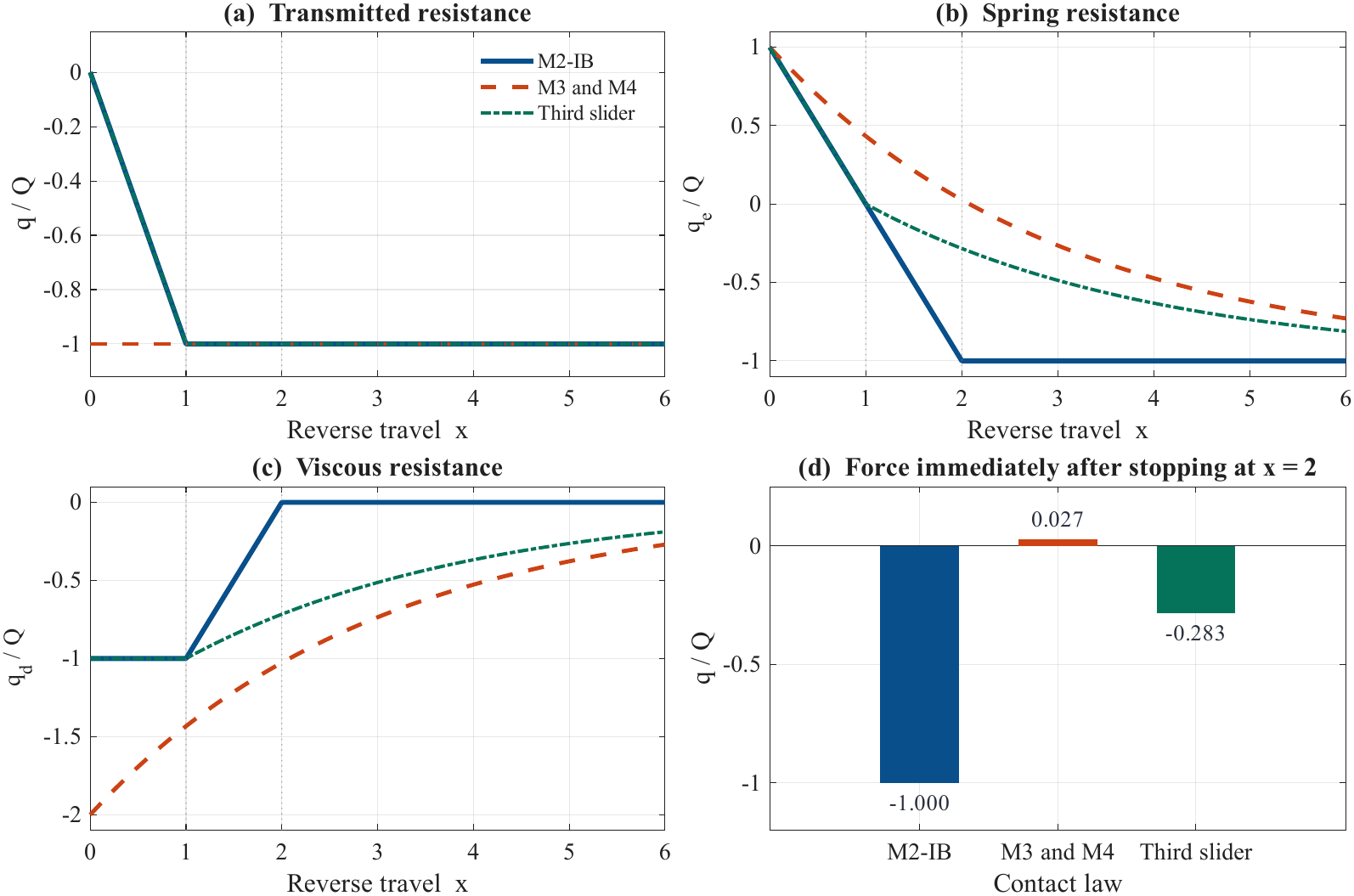}
\caption{P3 for $c_tV/Q=3$. Panels (a--c) show uninterrupted reversal. In (a) the third-slider curve overlies the M2-IB curve throughout. From $x=1$ all three resultants coincide. The spring and viscous components separate in (b,c). Panel (d) gives the result of setting $v_t=0$ at $x=2$ and holding displacement and friction limit fixed. The force after stopping measures the elastic state directly.}
\label{fig:p3_reversal}
\end{figure}

The three-slider network therefore reproduces the \emph{entire} M2-IB resultant history during reversal (Figure~\ref{fig:p3_reversal}(a)), even though the allocation of travel shifts at \(x=1\). To expose the differing internal states, the motion is stopped at \(x=2\) (Figure~\ref{fig:p3_reversal}(d)). Because the existing spring force lies inside the outer limit in each formulation and the imposed velocity vanishes, the dashpot immediately unloads. Writing \(h=c_tV/Q\), the transmitted resistances immediately after stopping are given by

\begin{equation}\label{eq:p3_hold_forces}
\frac{q_{\mathrm{hold}}}{Q}=
\begin{cases}
-1,&\text{M2-IB},\\
2e^{-2/h}-1,&\text{M3 and M4},\\
e^{-1/h}-1,&\text{additional slider}.
\end{cases}
\end{equation}

At \(h=3\), the spring in M3 and M4 still retains a small positive resistance after a displacement that fully reverses the M2-IB spring, whereas in the three-slider network the spring is reversed but only partially mobilised. An independent force bound and the rheological network used to realise it therefore convey distinct state information.

Unlike the delayed reversal of dynamic friction laws such as Dahl friction \citep[Fig.~8]{padthe2008}, the resultant tangential force in Eq.~\eqref{eq:p3_m3_m4_response} reverses instantaneously and only the internal elastic component lags. Equating the reverse-stroke duration \(2\tau/h\) to the zero-crossing time \(\tau\ln 2\) of the spring force defines the critical dimensionless speed and velocity

\begin{equation}\label{eq:p3_critical_speed}
h_c=\frac{2}{\ln 2}\simeq2.8854,\qquad
V_c=\frac{2Q}{c_t\ln 2}.
\end{equation}

For \(2<h<h_c\) the spring has already reversed when motion stops, at \(h=h_c\) it is unloaded, and for \(h>h_c\) it retains its original sign even though the same reverse travel fully mobilises the M2-IB spring in the opposite sense. As \(h\to\infty\) at fixed travel, \(q_{\mathrm{hold}}/Q\to1\) in M3 and M4 because nearly all reverse displacement is absorbed by the outer slider. More generally, stopping at \(x=X>0\) on the reverse sliding branch yields \(q_{\mathrm{hold}}/Q=2e^{-X/h}-1\) from Eq.~\eqref{eq:p3_m3_m4_response}, shifting the sign change to \(h=X/\ln 2\) whenever that value lies in the assumed regime \(h>2\). Thus the crossover is governed by the duration of the imposed stroke relative to the spring relaxation time.

\section{Isotropic tangential motion in three dimensions}\label{sec:3d}

The analysis of Sections~\ref{sec:m4} and~\ref{sec:paths} concerns motion along a fixed tangent. At a three-dimensional DEM contact, however, the tangential force, the spring deformation and both slips are vectors in the tangent plane, and their directions can change from one step to the next. The purpose of this section is to show that the double-slider update remains uniquely solvable, passive and implementable in this setting. The update is first cast as a convex incremental minimisation problem (Section~\ref{sec:3dvar}). The vector counterpart of the activation test and the equivalence with M3 under a non-decreasing friction limit are then established (Section~\ref{sec:3dequiv}), the division of slip between the two sliders in the limit of vanishing viscosity is identified (Section~\ref{sec:viscsel}), and the only case requiring iteration is reduced to a single scalar equation (Section~\ref{sec:simultaneous}).

\subsection{A variational form of the double-slider update}\label{sec:3dvar}

Because the tangential increment and both slip increments are vectors, reversal along a fixed axis is merely a special case of directional change, and the scalar sign arguments of Section~\ref{sec:m4} must be replaced by conditions on vector alignment and incremental work. Whereas \citet{castro2023} formulate a convex problem for a system of compliant frictional contacts, here the tangential increment at a single contact is prescribed and the unknowns are the motions of two sliders whose slip directions need not coincide.

The elastic deformation transported from the previous step is denoted by \(\bar{\boldsymbol\xi}^{\,n}\). Minimal-rotation (corotational) transport is assumed, preserving \(\|\bar{\boldsymbol\xi}^{\,n}\|\) and leaving stored elastic energy unchanged \citep[cf.][for the equivalent co-rotation of the stored force]{han2000}. Naive orthogonal projection onto the updated plane would instead shrink the norm, preserving admissibility in Section~\ref{sec:3dequiv} while introducing a geometric energy loss. As noted by \citet{kuhn2020}, an objective implementation must also specify how the local frame rotates with the bodies under a superposed rigid motion, and the construction below begins after that transport is completed.

Assuming isotropic stiffness and viscosity, the current friction disc is defined as \(\mathcal B_{q_{\max}}=\{\mathbf f\in\mathbb R^2:\|\mathbf f\|\le q_{\max}\}\), with \(q_{\max}=q_{\max}^{n+1}\) throughout this section. In continuous time with objective corotational rates in the tangent plane, the three-dimensional counterpart of Eqs.~\eqref{eq:m4_kinematics_forces}--\eqref{eq:m4_sliders} is written as \(\mathbf q_e=k_t\boldsymbol\xi\in q_{\max}\partial\|\dot{\mathbf u}_{\mathrm{in}}\|\) and \(\mathbf q=\mathbf q_e+c_t\dot{\mathbf y}\in q_{\max}\partial\|\dot{\mathbf u}_p\|\), subject to \(\dot{\mathbf u}_t=\dot{\mathbf y}+\dot{\mathbf u}_p\) and \(\dot{\mathbf y}=\dot{\boldsymbol\xi}+\dot{\mathbf u}_{\mathrm{in}}\).

To cast the backward-Euler update as a convex incremental minimisation problem, let \(\mathbf z=\bar{\boldsymbol\xi}^{\,n}+\Delta\mathbf y\) for a trial compliant increment \(\Delta\mathbf y\). The inner spring and inner slider partition \(\mathbf z\) between the new recoverable deformation \(\mathbf x\) and the inner slip \(\mathbf z-\mathbf x\). Minimising the sum of recoverable spring energy and inner slip dissipation defines the radial Huber function \citep{huber1964}

\begin{equation}\label{eq:huber_envelope}
\begin{aligned}
\phi(\mathbf z)
&=\min_{\mathbf x}\left\{\tfrac12 k_t\|\mathbf x\|^2+
q_{\max}\|\mathbf z-\mathbf x\|\right\}\\
&=\begin{cases}
\tfrac12 k_t\|\mathbf z\|^2,&k_t\|\mathbf z\|\le q_{\max},\\
q_{\max}\|\mathbf z\|-q_{\max}^2/(2k_t),&k_t\|\mathbf z\|>q_{\max}.
\end{cases}
\end{aligned}
\end{equation}

In proximal terminology, Eq.~\eqref{eq:huber_envelope} is the Moreau envelope of \(q_{\max}\|\cdot\|\) with parameter \(1/k_t\) \citep{parikh2014}. At fixed \(\|\mathbf x\|\), collinear alignment with \(\mathbf z\) minimises the slip distance, and minimising over the remaining scalar magnitude yields \(k_t\mathbf x=\Pi_{\mathcal B_{q_{\max}}}(k_t\mathbf z)=\nabla\phi(\mathbf z)\), with both branches sharing this gradient continuously on the yield boundary. Adding the viscous potential and outer slip dissipation produces the M4 incremental variational problem

\begin{equation}\label{eq:m4_variational}
\min_{\Delta\mathbf y}\left\{
\phi(\bar{\boldsymbol\xi}^{\,n}+\Delta\mathbf y)
+\tfrac12 b\|\Delta\mathbf y\|^2
+q_{\max}\|\Delta\mathbf u_t-\Delta\mathbf y\|\right\}.
\end{equation}

Here the factor \(1/2\) ensures that the derivative of the viscous potential equals the dashpot force, so the incremental viscous work is twice this potential. The minimisation problem in Eq.~\eqref{eq:m4_variational} is an incremental potential in the sense of \citet{ortiz1999}, combining the free energy with viscous and frictional dissipation potentials. Because \(q_{\max}^{n+1}\) changes from step to step, the frictional dissipation potentials depend explicitly on time while the free energy does not, so the admissible set of stored states moves with the friction limit.

Passivity limits the change in stored energy, whereas Eq.~\eqref{eq:t21_elastic_bound} limits its instantaneous value. As the friction limit falls, this ceiling can fall faster than the stored energy, as in P1, and the inner slider enforces Eq.~\eqref{eq:t21_elastic_bound} within the same potential. For \(b>0\), the objective is strongly convex and coercive, guaranteeing a unique minimiser. Setting \(\boldsymbol\xi^{n+1}=\mathbf x\), \(\Delta\mathbf u_{\mathrm{in}}=\mathbf z-\mathbf x\) and \(\Delta\mathbf u_p=\Delta\mathbf u_t-\Delta\mathbf y\), the first-order optimality conditions take the form

\begin{equation}\label{eq:m4_3d_optimality}
\mathbf q_e=k_t\mathbf x\in q_{\max}\partial\|\Delta\mathbf u_{\mathrm{in}}\|,\qquad
\mathbf q=\mathbf q_e+b\Delta\mathbf y
\in q_{\max}\partial\|\Delta\mathbf u_p\|.
\end{equation}

Because the subdifferential of the Euclidean norm is the closed unit disc at the origin and the unit vector along the argument elsewhere, each nonzero slip vector aligns with its conjugate force. Taking the corresponding scalar products leads to the discrete local work balance

\begin{equation}\label{eq:m4_3d_work_balance}
\begin{aligned}
\mathbf q\cdot\Delta\mathbf u_t-\Delta\Psi_t
={}&\tfrac12 k_t\|\boldsymbol\xi^{n+1}-\bar{\boldsymbol\xi}^{\,n}\|^2
+b\|\Delta\mathbf y\|^2\\
&+q_{\max}\big(\|\Delta\mathbf u_{\mathrm{in}}\|+\|\Delta\mathbf u_p\|\big)\ge0.
\end{aligned}
\end{equation}

Consequently, the elastic bound, the resultant bound and the local passivity inequality all remain valid under arbitrary changes of tangential direction, even when the two slip vectors are non-parallel.

\subsection{Vector activation test and equivalence under non-decreasing friction limit}\label{sec:3dequiv}

\textbf{Proposition 2 (isotropic update).} For \(b>0\), equal inner and outer friction limits and norm-preserving transport as in Section~\ref{sec:3dvar}, the inner slip increment vanishes if and only if the spring force returned by M3 lies inside the current friction disc.

\textbf{Proof.} Writing \(\mathbf a=\bar{\boldsymbol\xi}^{\,n}\), the M3 update first projects the trial resultant onto the current disc, yielding

\begin{equation}\label{eq:m3_3d_candidate}
\mathbf q^{(3)}=\Pi_{\mathcal B_{q_{\max}}}\!\left(k_t\mathbf a+(k_t+b)\Delta\mathbf u_t\right),\qquad
\mathbf q_e^{(3)}=\frac{b k_t\mathbf a+k_t\mathbf q^{(3)}}{b+k_t}.
\end{equation}

Whenever outer slip occurs, radial projection ensures that it is parallel to the returned resultant. If \(\mathbf q_e^{(3)}\in\mathcal B_{q_{\max}}\), the M3 increment satisfies Eq.~\eqref{eq:m4_3d_optimality} with zero inner slip, and uniqueness of the minimiser in Eq.~\eqref{eq:m4_variational} establishes that it also solves M4. Conversely, any M4 solution with zero inner slip reduces directly to the M3 equations, so its spring force must coincide with the M3 candidate and therefore lie inside \(\mathcal B_{q_{\max}}\).

\textbf{Corollary.} Whenever \(k_t\|\mathbf a\|\le q_{\max}^n\le q_{\max}^{n+1}\), both \(k_t\mathbf a\) and \(\mathbf q^{(3)}\) lie in the current friction disc, and hence so does their convex combination \(\mathbf q_e^{(3)}\) in Eq.~\eqref{eq:m3_3d_candidate}. For \(b>0\) with norm-preserving elastic transport between steps, the induction of Section~\ref{sec:m4equiv} then applies unchanged, so M3 and M4 coincide for every history of non-decreasing friction limit from an admissible initial state, regardless of directional changes in the tangent plane. Moreover, a non-decreasing friction limit is sufficient rather than necessary: Proposition 2 also covers load reductions during which the returned spring force remains admissible.

\subsection{Slip partition selected by vanishing branch viscosity}\label{sec:viscsel}

When viscosity vanishes at fixed timestep, the total slip is fixed by the M1 return, yet the placement of the dashpot still selects a unique division between inner and outer slip. With all other step data fixed, we examine the single-step limit \(b=c_t/\Delta t\to0^+\) (refining \(\Delta t\) at fixed viscosity defines a distinct limit, and convergence of full rate-independent evolutions including jumps requires separate treatment; see \citealp{mielke2016}).

The viscous term \(\frac12 b\|\Delta\mathbf y\|^2\) in Eq.~\eqref{eq:m4_variational} acts as a Tikhonov regularisation in the compliant increment, so the positive-viscosity solution converges as \(b\to0^+\) to the minimiser of the \(b=0\) objective having minimum Euclidean norm, a finite-dimensional instance of the viscosity selection principle \citep{attouch1996}. Physically, a vanishing dashpot still penalises motion of the compliant branch, so among the partitions that give the same force, state and work it selects the one that moves the branch least. A direct proof is given in Appendix~\ref{app:viscsel}.

For a positive friction limit the selected partition is explicit. With \(\mathbf d=\Delta\mathbf u_t\), \(\mathbf a=\bar{\boldsymbol\xi}^{\,n}\) and

\[
\mathbf x_0=\frac{\Pi_{\mathcal B_{q_{\max}}}(k_t(\mathbf a+\mathbf d))}{k_t},
\quad \mathbf e=\mathbf x_0-\mathbf a,\quad
\mathbf p=\mathbf d-\mathbf e ,
\]

the set of \(b=0\) minimisers is the closed segment joining \(\mathbf e\) (all slip at the outer slider) and \(\mathbf d\) (all slip at the inner slider), since the triangle inequality makes every division of the same total slip along \(\mathbf p\) equally costly, and projecting the origin onto this segment yields

\begin{equation}\label{eq:vanishing_viscosity_partition}
\begin{aligned}
\Delta\mathbf y_0&=\mathbf e+\alpha\mathbf p,\qquad
\alpha=\min\left(1,\max\left(0,-\frac{\mathbf e\cdot\mathbf p}{\|\mathbf p\|^2}\right)\right),\\
\Delta\mathbf u_{\mathrm{in}}&=\alpha\mathbf p,\qquad
\Delta\mathbf u_p=(1-\alpha)\mathbf p ,
\end{aligned}
\end{equation}

where \(\alpha=0\) is adopted when \(\mathbf p=\mathbf0\). At a zero friction limit both slip costs vanish and the minimum-norm choice reduces to \(\Delta\mathbf y_0=\mathbf0\).

When the old spring force lies inside the current disc, projection ensures \(\mathbf e\cdot\mathbf p\ge0\), so any slip occurs entirely at the outer slider, consistent with Section~\ref{sec:3dequiv}. At fixed displacement under a falling bound, \(\mathbf d=\mathbf0\) is itself the minimum-norm point, and the inner slider accommodates the entire excess. Other conventions, such as assigning all slip to the outer slider or sharing it equally, give the same transmitted force, updated elastic state and total slip work, so the selection is a statement about where the dashpot is placed rather than about the response, and it affects only diagnostics that distinguish inner from outer slip (Section~\ref{sec:limits}).

As an illustration in dimensionless scalar units, let \(k_t=q_{\max}=1\), \(\xi^n=2\) immediately after a reduction of the friction limit and \(\Delta u_t=0.5\). The M1 return yields \(\xi^{n+1}=1\), giving an elastic increment of \(-1\) and total slip of \(1.5\), so the minimiser segment \([-1,0.5]\) contains the origin. Equation~\eqref{eq:vanishing_viscosity_partition} therefore selects a stationary compliant branch with inner slip \(1\) and outer slip \(0.5\), whereas equal slips of \(0.75\) would produce the same final spring force while introducing a compliant increment of \(-0.25\).

\subsection{Simultaneous activation of both sliders}\label{sec:simultaneous}

Suppose that for \(b>0\) and \(q_{\max}>0\), the M3 candidate fails the elastic admissibility test in Proposition 2. Inner slip must then occur, although outer slip need not accompany it. The outer-locked branch (\(\Delta\mathbf y=\Delta\mathbf u_t\)) is tested by evaluating

\begin{equation}\label{eq:m4_3d_outer_locked}
\mathbf q_{\mathrm{lock}}=
\Pi_{\mathcal B_{q_{\max}}}\!\left(k_t(\mathbf a+\Delta\mathbf u_t)\right)
+b\Delta\mathbf u_t.
\end{equation}

If \(\|\mathbf q_{\mathrm{lock}}\|\le q_{\max}\), the optimality conditions in Eq.~\eqref{eq:m4_3d_optimality} are satisfied with the outer slider locked; otherwise both sliders activate simultaneously. Although the direction of outer slip is initially unknown, its alignment with \(\mathbf q\) together with the isotropy of the inner projection allows both the direction and the full state to be recovered from a single scalar equation for the outer slip magnitude. Appendix~\ref{app:B} derives this exact scalar reduction, proves strict monotonicity and establishes a finite bracket. Only this final branch requires iterative solution. Appendix~\ref{app:verification} documents its root accuracy, and Algorithm 1 in Appendix~\ref{app:algorithm} summarises the complete update.

\section{Type C rolling resistance}\label{sec:rolling}

Rolling resistance regulates particle rotation in shear bands \citep{iwashita1998}. In the classification of \citet{ai2011} \citep[see also][]{wensrich2012}, Type C models resist the relative rolling rotation by an elastic-plastic rotational spring, usually with a parallel rotational dashpot, and limit the resulting moment by a maximum rolling moment proportional to the normal force. A Type C model is therefore the rotational counterpart of a tangential SDS model: the rolling rotation, the resisting moment and the maximum rolling moment take the places of the tangential displacement, the resultant tangential force and the friction limit. An elastic rolling spring with a limiting moment consequently raises the same stored-energy question as tangential compliance.

Each tangential law has a rolling analogue, obtained by the work-conjugate substitutions listed in Table~\ref{tab:work_conjugate} and denoted by R in place of M. R1 is the elastic rolling spring with a moment limit, R2-SC and R2-IB add slip-cut and independently bounded rolling damping, R3 is the rotational C-SDS law and R4 is the rotational double-slider law. R2-SC corresponds to the elastic-plastic spring-dashpot model of \citet{ai2011} with its damping factor at capacity set to \(f=0\), with one difference at exact mobilisation: Eq.~\eqref{eq:m2sc_update} retains damping when the trial elastic moment equals the capacity in magnitude, including when both vanish.

The tangential constructions are transferred under independent tangential and rolling limits sharing a common prescribed normal load, without assuming a particular software implementation or default values of \(\beta_r\), \(\mu_r\) or \(\zeta_r\). The transfer is legitimate because every tangential result used concerns a single scalar work-conjugate pair with its own limit, and for the same reason it does not extend to coupled force-moment yield.

\subsection{Moment, rotation and contact power}\label{sec:rollpower}

Let \(\theta_r\) denote the signed relative rolling rotation, with \(\omega_r=\dot\theta_r=\omega_1-\omega_2\) for two bodies in planar motion (the objective relative spin, vanishing under rigid-body rotation of the pair and work-conjugate to an equal-and-opposite couple \(\pm M_r\) for arbitrary radii) and \(\omega_r=\omega_y\) for a sphere on a horizontal wall. Defining the resisting moment \(M_r\) so that \(M_r\omega_r\) is the power supplied to the rolling element, the total mechanical power imparted to the sphere by the tangential force and contact moment is written as

\begin{equation}\label{eq:rolling_contact_power}
-qv_x+(\ell q-M_r)\omega_y=-qv_t-M_r\omega_r.
\end{equation}

Thus the transmitted shear force contributes its torque through the kinematic lever arm \(\ell\) exactly once, the independent rolling couple supplies the second term, and no inner slider introduces an additional torque on the particle.

The limiting rolling moment is defined as \(M_{r,\max}=\mu_r R^*N\), where \(R^*=(R_1^{-1}+R_2^{-1})^{-1}\) for two particles and \(R^*=R\) at a wall; this effective radius establishes a moment scale distinct from the instantaneous kinematic lever arm \(\ell\) in Eq.~\eqref{eq:rolling_contact_power}. The ideal rolling reference R0 satisfies \(M_r\in M_{r,\max}\partial|\omega_r|\) and therefore admits any balancing moment within the limit at zero spin, whereas a Type A sign rule assigning zero moment at rest represents a specific selection that can produce different subsequent motion. Table~\ref{tab:work_conjugate} summarises the work-conjugate correspondence between the two scalar channels.

\begin{table}[t]
\centering
\small
\caption{Work-conjugate quantities for the two scalar channels. The pairings apply to independent friction limits. The symbols \(y_r\), \(\theta_p\) and \(\theta_{\mathrm{in}}\) denote the compliant rotation, outer rolling slip and inner rolling slip.}
\label{tab:work_conjugate}
\begin{tabular}{@{}lll@{}}
\toprule
Quantity & Tangential & Rolling \\
\midrule
Total motion and rate & \(u_t,\ v_t\) & \(\theta_r,\ \omega_r\) \\
Recoverable deformation & \(\xi\) & \(\theta_e\) \\
Compliant motion & \(y\) & \(y_r\) \\
Outer and inner slip & \(u_p,\ u_{\mathrm{in}}\) & \(\theta_p,\ \theta_{\mathrm{in}}\) \\
Resistance & \(q=q_e+q_d\) & \(M_r=M_{r,e}+M_{r,d}\) \\
Strength & \(\mu N\) & \(\mu_r R^*N\) \\
Stiffness and viscosity & \(k_t,\ c_t\) & \(k_r,\ c_r\) \\
Stored energy & \(\Psi_t=k_t\xi^2/2\) & \(\Psi_r=k_r\theta_e^2/2\) \\
Relaxation time & \(\tau=c_t/k_t\) & \(\tau_r=c_r/k_r\) \\
\bottomrule
\end{tabular}
\end{table}

\subsection{Recoverable rotation and inner release}\label{sec:rollinner}

Under the work-conjugate substitutions of Table~\ref{tab:work_conjugate}, R1, R2-SC and R2-IB inherit the scalar return rules, endpoint sampling, signed history and work conventions of Appendix~\ref{app:A}, including the zero-capacity equality branch of R2-SC noted in Section~\ref{sec:m2sc}.

In R3, compatibility gives \(\theta_r=\theta_e+\theta_p\) with \(M_r=k_r\theta_e+c_r\dot\theta_e\), so the rolling spring can retract against the dashpot when the moment capacity decreases. To impose the rotational counterpart of T2.1, R4 introduces an inner rolling slip \(\theta_{\mathrm{in}}\) governed by

\begin{equation}\label{eq:r4_constitutive}
\begin{aligned}
\theta_r&=y_r+\theta_p,\qquad y_r=\theta_e+\theta_{\mathrm{in}},\\
M_{r,e}&=k_r\theta_e,\qquad M_{r,d}=c_r\dot y_r,\qquad M_r=M_{r,e}+M_{r,d},\\
M_{r,e}&\in M_{r,\max}\partial|\dot\theta_{\mathrm{in}}|,\qquad
M_r\in M_{r,\max}\partial|\dot\theta_p|.
\end{aligned}
\end{equation}

Whenever \(M_{r,\max}\) falls below \(|M_{r,e}|\), the rolling spring can release its mobilisation even at fixed total rotation. Adopting equal inner and outer moment thresholds enforces the same pair of requirements derived in Section~\ref{sec:m4form}, now applied to recoverable moment and sustained rolling. A dimensionally convenient stiffness parametrisation is \(k_r=\beta_r k_t R^{*2}\), although the channel analogy itself does not prescribe a specific value of \(\beta_r\).

\subsection{Combined energy balance and storage ceiling}\label{sec:rollenergy}

From the constitutive relations in Eq.~\eqref{eq:r4_constitutive}, the continuous rolling dissipation rate takes the non-negative form

\begin{equation}\label{eq:r4_dissipation}
M_r\omega_r-\dot\Psi_r
=c_r\dot y_r^2+M_{r,\max}\big(|\dot\theta_{\mathrm{in}}|+|\dot\theta_p|\big).
\end{equation}

For a backward-Euler step, the corresponding incremental dissipation terms are \((c_r/\Delta t)(\Delta y_r)^2\) and \(M_{r,\max}^{n+1}(|\Delta\theta_{\mathrm{in}}|+|\Delta\theta_p|)\), together with the endpoint term \(\frac12 k_r(\Delta\theta_e)^2\). Summing the independent tangential and rolling endpoint identities therefore yields

\begin{equation}\label{eq:combined_passivity}
q^{n+1}\Delta u_t+M_r^{n+1}\Delta\theta_r-\Delta(\Psi_t+\Psi_r)\ge0.
\end{equation}

Moreover, for the M4+R4 pairing, the total recoverable contact energy is bounded by

\begin{equation}\label{eq:combined_energy_ceiling}
\Psi_t+\Psi_r\le\frac{N^2}{2}
\left(\frac{\mu^2}{k_t}+\frac{\mu_r^2 R^{*2}}{k_r}\right).
\end{equation}

For fixed geometry and coefficients, both limits are non-decreasing whenever \(N\) is non-decreasing, so the corollary of Section~\ref{sec:m4equiv} applies in each channel and the M3+R3 and M4+R4 updates coincide from admissible initial states with positive damping. Although the normal load is shared and particle velocities are coupled dynamically through Eq.~\eqref{eq:rolling_contact_power}, each channel can be audited independently for passivity. A moment capacity that depends on tangential mobilisation would require a joint yield surface and coupled flow rule.

\subsection{Two relaxation times in the same unloading event}\label{sec:rollrelax}

To examine how a common normal unloading affects both channels simultaneously, path P1 is repeated with both total tangential displacement and total rotation held fixed, starting with both springs fully mobilised in the positive direction. Letting \(N\) decrease linearly to zero over time \(T\) and defining \(\varphi(s)=(1-e^{-s})/s\), the forces and moments of both pairings follow their respective bounds throughout the ramp. Applying Eq.~\eqref{eq:p1_energy_fractions} independently to each channel yields the pre-deletion energies

\begin{equation}\label{eq:rolling_p1_energies}
\begin{aligned}
(\Psi_t+\Psi_r)_{\mathrm{M3+R3}}(T)
&=\Psi_t(0)\varphi(T/\tau)^2+\Psi_r(0)\varphi(T/\tau_r)^2,\\
(\Psi_t+\Psi_r)_{\mathrm{M4+R4}}(T)&=0,
\end{aligned}
\end{equation}

while the mixed pairings M3+R4 and M4+R3 retain only the first and second terms, respectively. In the separated regime \(\tau\ll T\ll\tau_r\), the tangential spring of M3 nearly relaxes while the rolling spring of R3 retains most of its initial energy. Whether such separation occurs in practice depends directly on the damping convention.

For a sphere contacting a wall with \(c_t=2\zeta_t\sqrt{k_t m^*}\), \(c_r=2\zeta_r\sqrt{k_r I_r^*}\), \(m^*=m\) and \(I_r^*=I+mR^2\) \citep{ai2011}, substituting \(k_r=\beta_r k_t R^2\) and \(I=\beta_I mR^2\) yields the relaxation-time ratio

\begin{equation}\label{eq:rolling_relaxation_ratio}
\frac{\tau_r}{\tau}=
\frac{\zeta_r}{\zeta_t}\sqrt{\frac{I_r^* k_t}{m^* k_r}}
=\frac{\zeta_r}{\zeta_t}\sqrt{\frac{1+\beta_I}{\beta_r}}.
\end{equation}

For a homogeneous solid sphere with equal nominal damping ratios and \(\beta_r=1\), Eq.~\eqref{eq:rolling_relaxation_ratio} evaluates to \(\tau_r/\tau=\sqrt{1.4}\simeq1.18\), so the retained fractions in the two springs are comparable. A wide separation of timescales requires either a substantially softer rolling spring or a large ratio \(\zeta_r/\zeta_t\). It should be noted that Eq.~\eqref{eq:rolling_relaxation_ratio} compares prescribed-motion relaxation times, whereas the decay rates of coupled particle modes also depend on inertia.

Finally, during pure rolling \(v_t=0\) while \(\omega_r\) remains nonzero, so a tangential dashpot driven by total relative velocity supplies zero damping power. Although an internal branch may continue to release previously stored energy, rolling viscosity provides the direct mechanism for attenuating rolling motion whenever its own compliant rotation evolves.

\section{Discussion}\label{sec:discussion}

\subsection{Identification from force measurements}\label{sec:identification}

During steady forward sliding at a constant friction limit, all four damped laws converge to the same resistance: the spring remains fully mobilised and no persistent viscous drag survives. A measurement recorded solely after this steady state is reached therefore cannot identify which velocity drives the dashpot. Small sticking oscillations can constrain stiffness and viscosity for a known inertia, yet the observed decay rate is identical across all four laws while their friction bounds remain inactive.

Selecting an informative test therefore depends on the mechanism under scrutiny. Rapid reversal from a known elastic state probes whether the opposing viscous force obeys an independent bound, and, as P3 shows, a displacement hold can be more informative than extended travel: before the hold, even the complete resultant force history cannot separate the algebraic projection of M2-IB from the three-slider network, whereas the hold immediately exposes their differing elastic states.

For distinguishing M3 from M4 the restriction is stronger still. No sequence of tangential reversals at a constant friction limit can activate the inner slider from an admissible initial state (Section~\ref{sec:3dequiv}), and complete unloading along P1 yields identical transmitted forces. Partial unloading followed by reloading along P2 generates an observable difference, and Eq.~\eqref{eq:p2_final_resistance} specifies its dependence on excursion depth and duration once \(\tau\) has been estimated independently.

Because M1, M2-SC and M2-IB also terminate P2 at \(\lambda Q\) from the same fully mobilised initial state (owing to the vanishing imposed tangential velocity), a final force of \(\lambda Q\) separates M3 from M4 without uniquely identifying M4. Conversely, observing a return above \(\lambda Q\) would contradict the combination of an instantaneous elastic bound and a locked spring on reloading under these conditions, without isolating which assumption failed.

In any physical test, displacement drift, uncertainty in initial mobilisation and force-sampling resolution must be weighed against the predicted separation. In particular, the near-zero hold forces of M3 and M4 at \(h=3\) are highly sensitive to speed or stopping-position errors because the stroke terminates near the sign change in Eq.~\eqref{eq:p3_critical_speed}. Very fast ramps maximise this separation, but as it approaches the plateau \(1-\lambda\) it becomes insensitive to relative changes in \(\tau\), so discriminating between the laws and estimating the relaxation time are distinct experimental objectives.

For reproducibility, a report of a regularised tangential law should specify:
\begin{itemize}
\tightlist
\item the stored variable and its transport rule under rotation of the contact normal;
\item the velocity driving each dashpot and the activation criterion of each slider;
\item the normal force entering the friction limit, its sampling instant and the separate force limits;
\item the initial elastic state, the timestep and the history-deletion rule;
\item the viscous and slider work, reported separately from the endpoint term \(D_a\) and from any elastic energy discarded upon deletion.
\end{itemize}

\subsection{Limits of the constitutive interpretation}\label{sec:limits}

The stored-energy ceiling in Eq.~\eqref{eq:t21_elastic_bound} is a modelling postulate on recoverable mobilisation within a lumped contact element. Under the equivalence conditions of Section~\ref{sec:3dequiv}, the inner slider of M4 remains inactive during loading at a constant friction limit, while the overall law still exhibits hysteresis through viscosity and outer slip, its inner motion does not describe the progressive spread of peripheral microslip within a real contact patch. Fitting M4 to a measured force loop therefore cannot establish the spatial distribution of slip.

This distinction is equally important when a contact energy partition is transferred to secondary physical models. Gross sliding distance is obtained by integrating \(|\dot u_p|\), whereas its work weights that distance by the instantaneous friction limit. Because inner slip can occur at zero total displacement, counting it in wear distance or frictional heating requires an independent physical justification. Similarly, the work attributed to \(D_a\) in Eq.~\eqref{eq:p1_m4_discrete_partition} is a consequence of endpoint sampling, and a coarse step taken across an unobserved dip in the friction limit can miss inner release entirely, since contractivity of a relaxation update does not compensate for an unresolved input history.

The shrinking contact area that motivates Eq.~\eqref{eq:t21_elastic_bound} generally modifies contact stiffness as well. For Hertzian scaling with \(k_t\propto\delta_n^{1/2}\) and \(q_{\max}\propto\delta_n^{3/2}\), the elastic energy ceiling \(q_{\max}^2/(2k_t)\) scales as \(\delta_n^{5/2}\), whereas retaining a bounded nonzero deformation yields \(\Psi_t\propto\delta_n^{1/2}\) and transporting a fixed nonzero spring force yields \(\Psi_t\propto\delta_n^{-1/2}\), which shows why the transported quantity must be specified. Under variable stiffness, the rate of change of stored energy becomes

\begin{equation}\label{eq:variable_stiffness_energy}
\dot\Psi_t=q_e\dot\xi+\tfrac12\dot k_t\xi^2.
\end{equation}

Extending the present power balances to variable stiffness therefore requires an explicit model of the energy exchange with normal motion, and analogous care is needed when \(R^*\) or \(k_r\) varies. Likewise, the independent scalar rolling law leaves vector rolling, twisting and coupled force-moment yield surfaces outside the present scope.

\section{Conclusions}\label{sec:conclusions}

This work has interpreted the damped regularisations of Coulomb friction used in explicit DEM from a constitutive point of view, asking whether the instantaneous friction limit should bound only the resultant tangential force or also the recoverable elastic force as the normal load decreases. Coulomb's law does not make this choice, and the existing laws make it differently.

Each law has been represented as a rheological network that identifies its stored variable, its dashpot velocity and the forces it bounds. Passivity and resultant admissibility (Tier I) are distinct from stored-energy admissibility (Tier II). The algebraic rules impose their bounds by projection on forces driven by the total relative velocity, whereas the continuous spring-dashpot-slider law (M3) derives its dashpot velocity from the rheological network and satisfies Tier I, yet its spring force can exceed a falling friction limit.

A new double-slider law (M4) has been proposed to occupy the remaining combination. An inner slider in series with the spring bounds the recoverable force, and equal inner and outer thresholds are selected by the elastic bound and by full Coulomb mobilisation in steady sliding, so no parameter is added. For the backward-Euler updates, inner slip occurs if and only if the spring force returned by M3 exceeds the current bound. From admissible initial states with positive damping, the two laws therefore coincide under any history of non-decreasing friction limit, including direction changes in an isotropic tangent plane with norm-preserving transport, and differ only when unloading drives the returned spring force above the current friction limit.

The analytical loading paths have shown that agreement in transmitted force does not establish constitutive equivalence. Complete unloading conceals different stored energies behind identical forces, partial unloading followed by reloading exposes the difference in the final resistance, and reversal followed by arrest separates an independent viscous bound from a network that transmits the same resultant. Shorter unloading ramps amplify the separation in the final resistance, and after reversal and arrest the sign of the spring force in M3 and M4 is set by the stroke duration relative to the relaxation time. A return to the minimum friction limit after reloading is also consistent with the other spring-bounded laws, so it is the resistance after partial unloading and reloading, with the initial mobilisation and the relaxation time controlled, that distinguishes M3 from M4.

For \(\kappa_t=1\) and \(\zeta_t=0.3\) with undamped linear normal contact, a fully mobilised M3 spring retains about one eighth of its initial elastic energy after a linear unloading ramp of the corresponding duration, and a spring sliding throughout a sinusoidal impact from an unloaded state retains about one fifth of \(Q^2/(2k_t)\) at opening, whereas M4 retains none. This energy is discarded when the contact is deleted, and both estimates depend strongly on the contact parameters.

The isotropic M4 update is a strongly convex incremental problem with a unique solution, requiring iteration only when both sliders slip and then for one monotone scalar equation. In the vanishing-viscosity limit, the dashpot selects the division of slip between the two sliders without affecting the transmitted force or the stored state. The interpretation transfers to an independent scalar Type C rolling resistance, in which the tangential and rolling springs relax on separate timescales during a common normal unloading. These results apply to a single contact with constant stiffness and damping under prescribed normal load. Variable stiffness and coupled force-moment yield would require an explicit energy exchange with normal motion and a joint yield surface, respectively, and the consequences for particle assemblies are examined in the companion study.

\appendix
\numberwithin{equation}{section}
\renewcommand{\theequation}{\thesection\arabic{equation}}
\renewcommand{\theHequation}{\thesection\arabic{equation}}

\section{Scalar returns and finite-step predictions}\label{app:A}

This appendix collects the scalar discrete updates on which the passivity statements of Section~\ref{sec:classification} and Proposition 1 rest, together with the finite-step counterparts of the analytical predictions of Section~\ref{sec:paths} and the kinematics of the three-slider network used in P3.

\subsection{Elastic return and the two total-velocity rules}\label{app:returns}

The incoming deformation \(\xi^n\) is retained without prior clipping to the updated friction limit (with \(\xi^n=0\) for a fresh contact), and throughout this appendix \(q_{\max}\) denotes the non-negative endpoint friction limit. From the trial forces defined in Eq.~\eqref{eq:trial_forces}, the M1, M2-SC and M2-IB updates first compute

\begin{equation}\label{eq:A1_elastic_return}
q_e=P_{q_{\max}}(q_e^{\mathrm{tr}}),\qquad
\xi^{n+1}=q_e/k_t,\qquad
\Delta u_p=\Delta u_t-\Delta\xi.
\end{equation}

The viscous resistance is then taken as \(q_d=0\) for M1, Eq.~\eqref{eq:m2sc_update} for M2-SC and Eq.~\eqref{eq:m2ib_update} for M2-IB; in M2-SC, the equality branch retains the trial dashpot force while assigning zero displacement to slip. The projection in Eq.~\eqref{eq:A1_elastic_return} yields

\[
q_e\Delta u_p=
\frac{q_{\max}}{k_t}\max(0,|q_e^{\mathrm{tr}}|-q_{\max})\ge0,
\]

and substituting \(q=q_e+q_d\) into Eq.~\eqref{eq:discrete_work_balance} leads to

\begin{equation}\label{eq:A2_m1_m2_work}
D_{\mathrm{loc}}=D_a+q_e\Delta u_p+q_d\Delta u_t.
\end{equation}

The viscous term vanishes for M1, equals either zero or \(c_t v_t^2\Delta t\) for M2-SC, and satisfies \(q_d=\alpha_d c_t v_t\) with \(0\le\alpha_d\le1\) for M2-IB (since \(0\in\mathcal I\) in Eq.~\eqref{eq:m2ib_update}). Consequently, all three updates are locally passive.

\subsection{Correspondence of M3 with the C-SDS law}\label{app:csds}

To verify direct equivalence with \citet{fuhrer2024}, let \(\mathbf s=\dot{\mathbf u}_p\) denote their slip velocity and \(\mathbf F=-\mathbf q\) their tangential force applied to the moving surface, with damping coefficient \(c_t>0\). Their Eqs. (4)--(10) are then recast in a common tangent frame as

\[
\mathbf q=\Pi_{\mathcal B_{q_{\max}}}(k_t\boldsymbol\xi+c_t\mathbf v_t),
\qquad c_t\dot{\boldsymbol\xi}=\mathbf q-k_t\boldsymbol\xi ,
\]

where \(\Pi_{\mathcal B_{q_{\max}}}\) denotes projection onto the closed force disc of radius \(q_{\max}\). When the trial force lies within the disc, the spring accommodates the full relative velocity. Outside the disc, the excess trial force equals \(c_t\mathbf s\) and aligns with the returned resistance, recovering the vector counterpart of Eq.~\eqref{eq:m3_constitutive}. This equivalence pertains to the continuous contact law, while the backward-Euler discretisation adopted here is detailed in Section~\ref{sec:m4equiv}.

\subsection{Series return for M3}\label{app:m3return}

Introducing the strictly increasing function \(G_3(z)=k_t(\xi^n+z)+bz\), the M3 update tests whether \(|G_3(\Delta u_t)|=|q^{\mathrm{tr}}|\le q_{\max}\). Both acceptance and correction are covered compactly by

\begin{equation}\label{eq:A3_m3_return}
q=P_{q_{\max}}(q^{\mathrm{tr}}),\qquad
\Delta\xi=\frac{q-k_t\xi^n}{k_t+b},\qquad
\Delta u_p=\Delta u_t-\Delta\xi.
\end{equation}

On acceptance (including boundary equality), \(\Delta\xi=\Delta u_t\); on correction, monotonicity determines the slip direction so that \(q\Delta u_p=q_{\max}|\Delta u_p|\), which remains valid at \(q_{\max}=0\). Since \(q_d=b\Delta\xi\), the endpoint work excess simplifies to

\begin{equation}\label{eq:A4_m3_work}
D_{\mathrm{loc}}=D_a+b(\Delta\xi)^2+q_{\max}|\Delta u_p|.
\end{equation}

While the same outer bound remains active, the difference between two histories subjected to an identical sequence of friction limits is multiplied after each step by \(b/(k_t+b)=1/(1+\Delta t/\tau)\in(0,1)\) for all positive \(\Delta t\) and \(c_t\), whereas on the locked branch a common displacement increment preserves the difference. Strict contraction therefore holds along the relaxation branch, yielding first-order convergence to the exponential response in Eq.~\eqref{eq:m3_constant_speed} over a fixed sliding interval as \(\Delta t\to0\).

\subsection{Double return for M4}\label{app:m4return}

For \(b>0\), the auxiliary function is defined as

\begin{equation}\label{eq:A5_g4_auxiliary}
G_4(z)=P_{q_{\max}}\!\left(k_t(\xi^n+z)\right)+bz.
\end{equation}

Because the inner projection is non-decreasing and \(bz\) is strictly increasing, \(G_4\) is continuous, strictly increasing and surjective. Setting \(q=P_{q_{\max}}(G_4(\Delta u_t))\), the outer slider locks with \(\Delta y=\Delta u_t\) if \(|G_4(\Delta u_t)|\le q_{\max}\); otherwise, \(G_4(\Delta y)=q\) is solved explicitly. Defining \(z_0=(q-k_t\xi^n)/(k_t+b)\) and \(e_0=k_t(\xi^n+z_0)\), the inverse is obtained as

\begin{equation}\label{eq:A6_m4_scalar_inverse}
\Delta y=
\begin{cases}
z_0,&|e_0|\le q_{\max},\\
(q-q_{\max}\operatorname{sgn}e_0)/b,&|e_0|>q_{\max}.
\end{cases}
\end{equation}

To verify the second branch, observe that if \(e_0>q_{\max}\) then \(G_4(z_0)<q\), so the root lies at a larger increment on the positive saturated branch (the negative case follows by symmetry). The updated state and both slip increments are then recovered from

\begin{equation}\label{eq:A7_m4_scalar_recovery}
\begin{aligned}
q_e&=P_{q_{\max}}(k_t(\xi^n+\Delta y)),&
\xi^{n+1}&=q_e/k_t,&q_d&=b\Delta y,\\
\Delta u_{\mathrm{in}}&=\Delta y-\Delta\xi,&
\Delta u_p&=\Delta u_t-\Delta y.
\end{aligned}
\end{equation}

Monotonicity of \(G_4\) ensures \(q\Delta u_p=q_{\max}|\Delta u_p|\), while the inner projection implies \(q_e\Delta u_{\mathrm{in}}=q_{\max}|\Delta u_{\mathrm{in}}|\); substituting Eq.~\eqref{eq:A7_m4_scalar_recovery} into the endpoint work balance therefore establishes Eq.~\eqref{eq:m4_discrete_work}.

To prove the activation criterion (Proposition 1), let \(z_3\) denote the M3 increment from Eq.~\eqref{eq:A3_m3_return}. If \(|k_t(\xi^n+z_3)|\le q_{\max}\), then \(G_4(z_3)=G_3(z_3)\) and the same increment satisfies the outer flow rule in both formulations, so uniqueness implies \(\Delta y=z_3\) and zero inner slip. Conversely, zero inner slip reduces Eq.~\eqref{eq:A7_m4_scalar_recovery} to an M3 solution, and uniqueness of Eq.~\eqref{eq:A3_m3_return} requires its spring force to coincide with the candidate in Eq.~\eqref{eq:m3_be_candidate}, which is therefore admissible. This establishes both directions of the equivalence; the same holds directly at \(q_{\max}=0\) and \(b>0\) via the zero-limit branch below (\(\Delta u_{\mathrm{in}}=\xi^n\ne0 \iff |q_e^{(3)}|=|b k_t\xi^n/(k_t+b)|>0\)).

In the degenerate case \(q_{\max}=0\) and \(b>0\), Eq.~\eqref{eq:A5_g4_auxiliary} requires \(\Delta y=0\), \(q=q_e=q_d=0\) and \(\xi^{n+1}=0\), yielding \(\Delta u_p=\Delta u_t\) and \(\Delta u_{\mathrm{in}}=\xi^n\). At \(b=0\), the M1 return is applied for \(\xi^{n+1}\): for a positive friction limit, \(\Delta y\) is obtained by projecting zero onto the closed interval between \(\Delta\xi\) and \(\Delta u_t\) (the scalar form of Eq.~\eqref{eq:vanishing_viscosity_partition}), whereas for a zero friction limit \(\Delta y=0\) is adopted; in both cases, \(\Delta u_{\mathrm{in}}=\Delta y-\Delta\xi\) and \(\Delta u_p=\Delta u_t-\Delta y\).

\subsection{Limits and history deletion}\label{app:limits}

For fixed step data, the projections in Eqs.~\eqref{eq:A1_elastic_return} and \eqref{eq:A3_m3_return} recover the M1 resistance as \(c_t\to0^+\), and the corresponding result for M4 follows from Eq.~\eqref{eq:m4_variational} or Eqs.~\eqref{eq:A5_g4_auxiliary}--\eqref{eq:A7_m4_scalar_recovery}. Although all four damped laws lose their viscous component during steady slip at constant positive friction limit, this limit need not be uniform in time. As \(k_t\) increases, \(\tau\) decreases as \(k_t^{-1}\) at fixed \(c_t\) and as \(k_t^{-1/2}\) at fixed nominal \(\zeta_t\), while the initial trial viscous resistance at fixed velocity grows as \(k_t^{1/2}\) and the step ratio \(\sigma_0=k_t v_0\Delta t/q_{\max}\) of Section~\ref{sec:m2sc} determines whether the first M2-SC step remains on the sticking branch. These relations specify precisely how the stiffness limit is taken.

At fixed positive stiffness under an elastic bound, \(\Psi_t\) vanishes alongside the friction limit. It should be noted that evaluating the law at a zero friction limit, recording the last positive-overlap energy and deleting contact history are three distinct operations: if deletion precedes zero-friction limit evaluation, any remaining elastic energy should be recorded at deletion, and a subsequent fresh contact starts from zero history. No opening convention is required to obtain Eq.~\eqref{eq:p1_energy_fractions} or Eq.~\eqref{eq:p2_final_resistance}.

\subsection{Finite-step predictions for P1, P2 and P3}\label{app:finite}

For P1, the discrete energy partition in M4 demonstrates the role of time discretisation. When the friction limit is reduced to zero over \(n\) equal decrements, the spring shortens by \(Q/(nk_t)\) per step, and Eq.~\eqref{eq:m4_discrete_work} leads to

\begin{equation}\label{eq:p1_m4_discrete_partition}
\sum_{j=1}^n D_a^j=\frac{\Psi_t(0)}{n},\qquad
W_{f,\mathrm{in}}=\left(1-\frac1n\right)\Psi_t(0).
\end{equation}

A single step to a zero friction limit removes the entire stored energy through the endpoint term \(D_a\), whereas resolving the same unloading over many steps assigns nearly all the release to inner slip. Although both discretisations end with an unloaded spring, their implications for interpreting contact dissipation are substantially different.

For P2, \(n\) equal steps are taken per ramp (including the minimum friction limit as a sampling point), with \(\delta=s/n\), \(A=(1+\delta)^{-1}\) and \(C=(1-\lambda)/s\). Denoting the normalised M3 spring force by \(E\) and the normalised endpoint friction limit by \(S\), Eq.~\eqref{eq:A3_m3_return} at fixed displacement reduces to

\begin{equation}\label{eq:A8_p2_discrete_rec}
E_j=\min\{E_{j-1},A E_{j-1}+(1-A)S_j\}.
\end{equation}

During unloading, the excess over the friction limit satisfies \(E_j-S_j=A(E_{j-1}-S_{j-1}+C\delta)\) from zero initial excess, reaching \(C(1-A^n)\) at the turning point. Re-indexing steps from the turn and continuing the sliding branch on reloading reverses the sign of the ramp term, yielding excess \(C[(2-A^n)A^j-1]\). Because the spring force decreases until this excess changes sign, the locked solution retains the minimum value along the continued branch:

\begin{equation}\label{eq:A9_p2_discrete_final}
E_{\mathrm{final}}=\lambda+C\min_{j=0,\ldots,n}
\{j\delta+(2-A^n)A^j-1\}.
\end{equation}

As \(n\to\infty\) at fixed \(s\), the normalised locking time approaches \(\ln(2-e^{-s})\), recovering Eq.~\eqref{eq:p2_final_resistance}, while M4 reaches \(\lambda\) identically on every grid. For \(\lambda=1/2\) and \(s=1\), Eqs.~\eqref{eq:A8_p2_discrete_rec}--\eqref{eq:A9_p2_discrete_final} yield \(0.751225\), \(0.745596\) and \(0.745006\) at \(n=10,100,1000\), corresponding to a relative error of \(0.088\%\) at \(n=100\) against the continuous M3 prediction. This represents a constitutive sampling error along a prescribed ramp, independent of stability constraints for free particle motion.

For P3, \(n\) increments are taken per unit of reverse travel \(x\) (placing both \(x=1\) and \(x=2\) on the grid), with normalised step duration \(1/(hn)\) and per-step decay factor \(B=(1+1/(hn))^{-1}\) under reverse saturation. For the three-slider network, backward Euler is applied to the dashpot with slider bounds enforced at the endpoint. Over the first \(n\) steps, the outer slider stays locked with \(q_d=-Q\), \(\Delta w=(-V+Q/c_t)\Delta t<0\) and \(q/Q=-j/n\) at step \(j\), first reaching \(-Q\) at \(j=n\) with zero outer slip. During the subsequent \(n\) steps (\(1\le i\le n\)), the third slider locks so that \(q_d/Q=-B^i\) and \(q_e/Q=B^i-1\), keeping the viscous force strictly inside its bound while \(\Delta u_p=(-V+QB^i/c_t)\Delta t<0\) and leaving the inner spring admissible throughout. At the first stationary evaluation following the stroke, the normalised hold forces are obtained as

\begin{equation}\label{eq:A10_p3_discrete_hold}
-1\quad\text{(M2-IB)},\qquad
2B^{2n}-1\quad\text{(M3 and M4)},\qquad
B^n-1\quad\text{(additional slider)}.
\end{equation}

Because the additional slider permits exponential relaxation only during the second half of the stroke, the continuous limits in Eq.~\eqref{eq:p3_hold_forces} are recovered as \(n\to\infty\). At \(h=3\) and \(n=100\), the discrete M3 and M4 value is \(0.027973\) compared with \(0.026834\) in continuous time, a small discrepancy relative to the initial resistance but appreciable relative to the residual itself.

\subsection{Sensitivity of the P2 separation}\label{app:p2sens}

To quantify the sensitivity of this contrast to the ramp duration, the normalised force difference in Eq.~\eqref{eq:p2_final_resistance} is denoted by \(G(s,\lambda)\), with \(f(s)=\ln(2-e^{-s})\). Differentiating with respect to \(s\) yields

\begin{equation}\label{eq:p2_sensitivity_ds}
\frac{\partial G}{\partial s}=
\frac{1-\lambda}{s^2}
\left[\frac{s e^{-s}}{2-e^{-s}}-\ln(2-e^{-s})\right]<0.
\end{equation}

Since \(f(0)=0\) and \(f''(s)=-2e^{-s}/(2-e^{-s})^2<0\), it follows that \(sf'(s)<f(s)\) for all \(s>0\). A shorter ramp leaves less time for the M3 spring to relax, whereas the M4 spring always reaches the prescribed minimum \(\lambda Q\). At fixed \(s\), the separation increases linearly with the unloading depth \(1-\lambda\).

For small errors in the ramp duration and relaxation time at fixed depth, first-order perturbation of Eq.~\eqref{eq:p2_final_resistance} leads to

\begin{equation}\label{eq:p2_perturbation}
\frac{\delta G}{G}\simeq
\left[\frac{s e^{-s}}{(2-e^{-s})\ln(2-e^{-s})}-1\right]
\left(\frac{\delta T}{T}-\frac{\delta\tau}{\tau}\right).
\end{equation}

At \(s=1\), the first bracket evaluates to \(-0.540\); with \(\lambda=1/2\), choosing \(s=0.9,1,1.1\) results in final M3 resistances of \(0.75883Q\), \(0.74494Q\) and \(0.73232Q\), respectively, whereas M4 yields \(0.5Q\) in every case. Although very fast ramps maximise contrast in the limit, \(G\) approaches a plateau where it becomes insensitive to relative changes in \(\tau\), demonstrating that discriminating between the laws and estimating the relaxation time represent distinct experimental objectives.

\subsection{Kinematics of the three-slider network under reversal}\label{app:threeslider}

For the additional network of Section~\ref{sec:p3}, placing a slider with friction limit \(Q\) in series with the dashpot across the branch displacement \(y\) and decomposing \(y=z+w\) (where \(z\) is dashpot deformation and \(w\) is slip of the third slider) yields \(q_d=c_t\dot z\in Q\partial|\dot w|\) and branch dissipation \(c_t\dot z^2+Q|\dot w|\).

Over \(0\le x<1\), the kinematics satisfy \(\dot y=-V\), \(\dot z=-Q/c_t\) and \(\dot w=-V+Q/c_t<0\). The outer slider remains locked because \(-Q<q=-Qx\le0\), and the elastic and viscous forces match Eq.~\eqref{eq:p3_m2ib_response}. At \(t_1=Q/(k_tV)\), the spring crosses zero, the outer slider initiates reverse motion and the third slider locks at \(q_d=-Q\). For \(t\ge t_1\), the solution is given by Eq.~\eqref{eq:p3_three_slider}. For \(t>t_1\), the viscous force stays strictly inside its bound and \(\dot u_p=-V+(Q/c_t)e^{-(t-t_1)/\tau}<0\), with both branches matching continuously in force at \(t_1\).

\section{Scalar solution of the isotropic double-slider update}\label{app:B}

This appendix supports Section~\ref{sec:3d}. It derives the scalar equation that governs the case in which both sliders slip, proves its monotonicity and establishes a finite bracket for its root, verifies the solution on an example with non-parallel slip increments, proves the vanishing-viscosity selection of Section~\ref{sec:viscsel} and summarises the complete update in Algorithm 1.

\subsection{Reduction to outer slip magnitude}\label{app:reduction}

We now examine the simultaneous-slip branch with \(b>0\) and \(q_{\max}=q_{\max}^{n+1}>0\) after both tests in Eqs.~\eqref{eq:m3_3d_candidate} and \eqref{eq:m4_3d_outer_locked} have failed. Writing \(\mathbf a=\bar{\boldsymbol\xi}^{\,n}\), \(\mathbf w=\mathbf a+\Delta\mathbf u_t\), \(\mathbf z=\mathbf a+\Delta\mathbf y\), \(f(\mathbf z)=\phi(\mathbf z)+\frac12 b\|\mathbf z-\mathbf a\|^2\) and denoting the outer slip magnitude by \(\gamma=\|\Delta\mathbf u_p\|\), the second optimality condition in Eq.~\eqref{eq:m4_3d_optimality} takes the form

\begin{equation}\label{eq:B1_proximal_condition}
\nabla f(\mathbf z)=\frac{q_{\max}}{\gamma}(\mathbf w-\mathbf z).
\end{equation}

For fixed \(\gamma>0\), Eq.~\eqref{eq:B1_proximal_condition} characterises the proximal point of \(f\) at \(\mathbf w\) with parameter \(\gamma/q_{\max}\) \citep{parikh2014}, which isotropy allows us to evaluate in closed form. Setting \(p=q_{\max}/\gamma\), \(d=b+p\) and \(\mathbf r=b\mathbf a+p\mathbf w\), Eq.~\eqref{eq:B1_proximal_condition} can be rearranged as

\[
\Pi_{\mathcal B_{q_{\max}}}(k_t\mathbf z)+d\mathbf z=\mathbf r.
\]

Because both terms on the left are radial, solving first for the magnitude and then for the direction yields

\begin{equation}\label{eq:B2_radial_solution}
\mathbf z(\gamma)=
\begin{cases}
\mathbf r/(k_t+d),&\|\mathbf r\|\le(1+d/k_t)q_{\max},\\[3pt]
\dfrac{\|\mathbf r\|-q_{\max}}{d}\,\dfrac{\mathbf r}{\|\mathbf r\|},&
\|\mathbf r\|>(1+d/k_t)q_{\max},
\end{cases}
\end{equation}

where the first branch includes \(\mathbf r=\mathbf0\). Defining \(\mathbf q(\gamma)=\nabla f(\mathbf z(\gamma))\), consistency of the outer slip magnitude requires the scalar residual equation

\begin{equation}\label{eq:B3_scalar_residual}
H(\gamma)=\frac{\|\mathbf q(\gamma)\|}{q_{\max}}-1
=\frac{\|\mathbf w-\mathbf z(\gamma)\|}{\gamma}-1=0.
\end{equation}

For small \(\gamma\), the first expression avoids subtracting two nearly equal displacement vectors when \(\nabla f\) is evaluated from the inner projection and viscous term. Once the root is determined, \(\Delta\mathbf y=\mathbf z-\mathbf a\) and Eq.~\eqref{eq:m4_3d_optimality} recover all remaining forces and slip increments.

\subsection{Strict monotonicity without differentiation at yield}\label{app:monotonicity}

Because \(\nabla f\) is the sum of a monotone projection term and an affine term of slope \(b\), it is strongly monotone with constant \(b\). For any \(0<\gamma_1<\gamma_2\), let \(\mathbf z_j=\mathbf z(\gamma_j)\) and \(\mathbf q_j=\mathbf q(\gamma_j)\). Neither force can vanish, since Eq.~\eqref{eq:B1_proximal_condition} would then imply \(\mathbf z_j=\mathbf w\) and \(\nabla f(\mathbf w)=\mathbf0\), contradicting failure of the locked test in Eq.~\eqref{eq:m4_3d_outer_locked}. Likewise, the two states cannot coincide, because \(\mathbf z_1=\mathbf z_2\) would imply \(\mathbf q_1=\mathbf q_2\ne\mathbf0\) and hence \((\gamma_2-\gamma_1)\mathbf q_1=\mathbf0\) from Eq.~\eqref{eq:B1_proximal_condition}. Consequently,

\[
0<b\|\mathbf z_1-\mathbf z_2\|^2
\le(\mathbf q_1-\mathbf q_2)\cdot(\mathbf z_1-\mathbf z_2).
\]

Substituting \(\mathbf z_j=\mathbf w-\gamma_j\mathbf q_j/q_{\max}\) and writing \(\rho_j=\|\mathbf q_j\|\), the Cauchy-Schwarz inequality yields

\begin{equation}\label{eq:B4_strict_monotonicity}
\begin{aligned}
0&<q_{\max}(\mathbf q_1-\mathbf q_2)\cdot(\mathbf z_1-\mathbf z_2)\\
&=(\gamma_1+\gamma_2)\mathbf q_1\cdot\mathbf q_2
-\gamma_1 \rho_1^2-\gamma_2 \rho_2^2\\
&\le (\rho_1-\rho_2)(\gamma_2\rho_2-\gamma_1\rho_1).
\end{aligned}
\end{equation}

If \(\rho_1\le\rho_2\), then \(\gamma_2>\gamma_1>0\) and \(\rho_2\ge\rho_1>0\) ensure \(\gamma_2\rho_2-\gamma_1\rho_1>0\), rendering the final product non-positive. It follows that \(\rho_1>\rho_2\), which establishes strict decrease of \(H(\gamma)\) across both radial branches, including any crossing of their shared boundary.

\subsection{Bracket, solution and degenerate cases}\label{app:bracket}

In the limit \(\gamma\to0^+\), Eq.~\eqref{eq:B2_radial_solution} implies \(\mathbf z\to\mathbf w\) and therefore \(H(0^+)=\|\mathbf q_{\mathrm{lock}}\|/q_{\max}-1>0\). At the upper extreme, let \(\mathbf z_\infty\) denote the unique minimiser of \(f\) obtained from Eq.~\eqref{eq:B2_radial_solution} at \(p=0\); since \(\nabla f(\mathbf z_\infty)=\mathbf0\), monotonicity and Eq.~\eqref{eq:B1_proximal_condition} yield

\begin{equation}\label{eq:B5_upper_bracket}
(\mathbf w-\mathbf z)\cdot(\mathbf z-\mathbf z_\infty)\ge0,\qquad
\|\mathbf w-\mathbf z\|\le\|\mathbf w-\mathbf z_\infty\|=\gamma_{\max}.
\end{equation}

This upper bound is strictly positive because \(\mathbf w\) fails the locked test, and Eq.~\eqref{eq:B3_scalar_residual} gives \(H(\gamma_{\max})\le0\). Continuity together with Eq.~\eqref{eq:B4_strict_monotonicity} therefore proves existence and uniqueness of the root in \((0,\gamma_{\max}]\).

While pure bisection is guaranteed to converge, a safeguarded Newton iteration accelerates convergence. The bracket is initialised using the one-sided limit at zero and the value at \(\gamma_{\max}\), returning the upper endpoint immediately if it is a root and otherwise evaluating the midpoint to replace the endpoint of matching sign. At each subsequent iteration, a Newton proposal is accepted only if \(H'\) exists and is negative at the current iterate and the proposed iterate lies in the central half of the current bracket. Otherwise the midpoint is selected, guaranteeing that every accepted step reduces the bracket width by at least one quarter. A dimensionless tolerance on \(|H|\) or a width tolerance scaled by \(\max(\gamma_{\max},q_{\max}/k_t)\) avoids unit-dependent lengths, after which Eq.~\eqref{eq:m4_3d_optimality} and the work partition are verified independently.

The degenerate cases \(q_{\max}=0\) and \(b=0\) require no solution of Eq.~\eqref{eq:B3_scalar_residual} and are treated in Steps 1 and 2 of Algorithm 1 (Appendix~\ref{app:algorithm}).

\subsection{Verification with non-parallel slip increments}\label{app:verification}

To verify the vector reduction and state reconstruction, we consider a dimensionless test case with \(k_t=b=q_{\max}=1\), \(\mathbf a=(3,-1)\) and \(\Delta\mathbf u_t=(-1,2)\), where the previous spring force exceeds the new friction limit as can occur after normal unloading. The exact solution is obtained as

\[
\Delta\mathbf y=(-1,1),\qquad
\Delta\mathbf u_{\mathrm{in}}=\mathbf q_e=(1,0),\qquad
\Delta\mathbf u_p=\mathbf q=(0,1).
\]

Here the force difference equals \(b\Delta\mathbf y\) and each slider slips along its conjugate force. The supplied work equals \(2\), balanced by a storage change of \(-4.5\), an endpoint term of \(2.5\), viscous work of \(2\) and slip dissipation of \(1\) at each slider, satisfying Eq.~\eqref{eq:m4_3d_work_balance} identically.

The accompanying script employs pure bisection with \(|H|<10^{-12}\) and an 80-iteration safeguard (without a bracket-width exit) as an independent derivative-free check on the analytical root, whereas the safeguarded Newton solver of Appendix~\ref{app:bracket} is exercised across random and modulated paths in the companion study. Convergence is achieved in 37 iterations. Evaluating for each slider the norm difference between its force and the unit-disc projection of the sum of force and slip increment yields a maximum residual of \(4.13\times10^{-13}\), alongside an absolute work residual of \(4.14\times10^{-13}\) in Eq.~\eqref{eq:m4_3d_work_balance}, confirming both the scalar root and the full vector reconstruction.

\subsection{Vanishing-viscosity selection of the slip partition}\label{app:viscsel}

Setting \(\mathbf d=\Delta\mathbf u_t\), \(\mathbf a=\bar{\boldsymbol\xi}^{\,n}\) and denoting the objective in Eq.~\eqref{eq:m4_variational} at \(b=0\) by \(F_0\), the viscous term \(\frac12 b\|\Delta\mathbf y\|^2\) acts as a Tikhonov regularisation in the compliant increment. The positive-viscosity solution \(\mathbf v_b=\Delta\mathbf y\) therefore converges as \(b\to0^+\) to the unique member of \(\mathcal S=\operatorname{argmin}F_0\) having minimum Euclidean norm, a finite-dimensional instance of the viscosity selection principle \citep{attouch1996}.

A direct proof, which also identifies the motion retained by the dashpot, is given here. The gradient bound in Eq.~\eqref{eq:huber_envelope} implies \(\phi(\mathbf a+\mathbf d)\le\phi(\mathbf a+\mathbf v)+q_{\max}\|\mathbf d-\mathbf v\|=F_0(\mathbf v)\), with equality at \(\mathbf v=\mathbf d\), so \(\mathcal S\) is nonempty, closed and convex. For every \(\mathbf v\in\mathcal S\), minimality in Eq.~\eqref{eq:m4_variational} yields

\begin{equation}\label{eq:vanishing_viscosity_bound}
0\le F_0(\mathbf v_b)-\min F_0
\le \tfrac12 b\big(\|\mathbf v\|^2-\|\mathbf v_b\|^2\big).
\end{equation}

It follows that \(\|\mathbf v_b\|\le\|\mathbf v\|\) for all \(\mathbf v\in\mathcal S\) (in particular \(\|\mathbf v_b\|\le\|\mathbf d\|\)). By continuity, every accumulation point as \(b\to0^+\) minimises \(F_0\) and achieves the minimum norm; strict convexity of the squared norm on \(\mathcal S\) guarantees uniqueness and hence convergence, while both the viscous force and its incremental work vanish.

With \(\mathbf x_0\), \(\mathbf e\) and \(\mathbf p\) as defined in Section~\ref{sec:viscsel}, the explicit partition for a positive friction limit follows from the triangle inequality. Applied to the two slip terms at fixed final elastic deformation, it reduces their combined cost to that of total slip, whose minimisation recovers the M1 projection. Equality in the triangle inequality requires both slips to align with \(\mathbf p\) (allowing either to vanish), so \(\mathcal S\) is precisely the closed segment joining \(\mathbf e\) and \(\mathbf d\), and projecting the origin onto this segment yields Eq.~\eqref{eq:vanishing_viscosity_partition}. At a zero friction limit both slip costs vanish, \(\mathbf x_0=\mathbf0\), \(\mathcal S\) spans the entire plane and the minimum-norm choice reduces to \(\Delta\mathbf y_0=\mathbf0\).

\subsection{Summary of the M4 update}\label{app:algorithm}

Algorithm 1 collects the tests of Sections~\ref{sec:m4equiv} and~\ref{sec:simultaneous} and Appendices~\ref{app:m4return} and~\ref{app:reduction}--\ref{app:bracket} in the order used for implementation. In the scalar case, \(\Pi_{\mathcal B_{q_{\max}}}\) reduces to \(P_{q_{\max}}\). Once Steps 3 and 4 fail, Step 5 is replaced by the second branch of Eq.~\eqref{eq:A6_m4_scalar_inverse}: with \(q=P_{q_{\max}}(G_4(\Delta u_t))\), \(z_0=(q-k_t\xi^n)/(k_t+b)\) and \(e_0=k_t(\xi^n+z_0)\), set \(\Delta y=(q-q_{\max}\operatorname{sgn}e_0)/b\), which gives \(\Delta y=0\) when \(q\) and \(e_0\) have the same sign.

\textbf{Algorithm 1.} Backward-Euler update of M4 at one contact. Input: transported deformation \(\mathbf a=\bar{\boldsymbol\xi}^{\,n}\), increment \(\mathbf d=\Delta\mathbf u_t\), stiffness \(k_t\), discrete viscous stiffness \(b=c_t/\Delta t\ge0\) and endpoint friction limit \(q_{\max}=q_{\max}^{n+1}\ge0\).

\begin{enumerate}
\def\labelenumi{\arabic{enumi}.}
\tightlist
\item
  If \(q_{\max}=0\), set \(\Delta\mathbf y=\mathbf 0\) and go to Step 6.
\item
  If \(b=0\), take the minimum-norm compliant increment \(\Delta\mathbf y\) from Eq.~\eqref{eq:vanishing_viscosity_partition} and go to Step 6.
\item
  \emph{M3 test, Eq.~\eqref{eq:m3_3d_candidate}.} Compute \(\mathbf q^{(3)}=\Pi_{\mathcal B_{q_{\max}}}\!\left(k_t\mathbf a+(k_t+b)\mathbf d\right)\) and \(\Delta\mathbf y=(\mathbf q^{(3)}-k_t\mathbf a)/(k_t+b)\). If \(k_t\|\mathbf a+\Delta\mathbf y\|\le q_{\max}\), go to Step 6 (Proposition 2).
\item
  \emph{Outer-locked test, Eq.~\eqref{eq:m4_3d_outer_locked}.} If \(\|\Pi_{\mathcal B_{q_{\max}}}(k_t(\mathbf a+\mathbf d))+b\mathbf d\|\le q_{\max}\), set \(\Delta\mathbf y=\mathbf d\) and go to Step 6.
\item
  \emph{Simultaneous slip.} Solve \(H(\gamma)=0\) in Eq.~\eqref{eq:B3_scalar_residual} on \((0,\gamma_{\max}]\) by the safeguarded iteration of Appendix~\ref{app:bracket}, evaluate \(\mathbf z(\gamma)\) from Eq.~\eqref{eq:B2_radial_solution} and set \(\Delta\mathbf y=\mathbf z-\mathbf a\).
\item
  \emph{Recovery.} Set \(\mathbf q_e=\Pi_{\mathcal B_{q_{\max}}}\!\left(k_t(\mathbf a+\Delta\mathbf y)\right)\), \(\boldsymbol\xi^{n+1}=\mathbf q_e/k_t\), \(\mathbf q=\mathbf q_e+b\Delta\mathbf y\), \(\Delta\mathbf u_{\mathrm{in}}=\mathbf a+\Delta\mathbf y-\boldsymbol\xi^{n+1}\) and \(\Delta\mathbf u_p=\mathbf d-\Delta\mathbf y\), and evaluate the work terms in Eq.~\eqref{eq:m4_3d_work_balance}.
\end{enumerate}

Steps 3 and 4 involve only projections, so the iterative Step 5 is reached only when both sliders move.

\noindent\textbf{Declaration of Generative AI Use.} Generative AI assistants were used as supporting tools during manuscript preparation. Their roles included checking mathematical derivations and algebraic steps; identifying possible logical gaps, redundancies and repetition; assisting with language polishing; and checking consistency of terminology, notation, equations and cross-references. They were used as assistants rather than as sources of scientific authority. All mathematical arguments, scientific interpretations, technical decisions and final text were reviewed and determined by the authors.

\bibliographystyle{plainnat}

\end{document}